\documentclass[11pt]{article}

\usepackage{cancel}

\newcommand{\be}{\begin{equation}}
\newcommand{\ee}{\end{equation}}
\newcommand{\bea}{\begin{eqnarray}}
\newcommand{\eea}{\end{eqnarray}}
\newcommand{\bg}{\begin{gather}}

\newcommand{\bseq}{\begin{subequations}}
\newcommand{\eseq}{\end{subequations}}

\renewcommand{\ln}{\mathop{\rm ln}\nolimits}

\def\be{\begin{eqnarray}}
\def\ee{\end{eqnarray}}

\usepackage{revsymb}
\usepackage{amsmath,amssymb}
\usepackage{array}
\usepackage{graphicx}
\usepackage{graphicx}
\usepackage{wrapfig}
\usepackage{color}
\usepackage{tensor}
\usepackage{hyperref}
\usepackage[sort,compress]{cite}
\usepackage{tikz}
\usepackage[T1]{fontenc}
\usepackage{multirow}
\usepackage{longtable}
\usetikzlibrary{decorations.pathmorphing, decorations.pathreplacing, decorations.shapes} 

\numberwithin{equation}{section}

\begin{document}
\title{\textbf{Scalar tidal Love numbers of the rotating Kerr-like wormhole}}
\vspace{1cm}
\author{ \textbf{ Vagif Tagiev }} 

\date{}
\maketitle
\begin{center}
    \emph{Institut Denis Poisson UMR-CNRS 7013,
  Universit\'e de Tours,}\\
  \emph{Parc de Grandmont, 37200 Tours, France} 

\end{center}

\vspace{0.5cm}





\begin{abstract}
We study the static scalar tidal Love numbers of a rotating Kerr-like wormhole. Using analytical connection formulas for the generalized Heun equation with five singular points, we obtain explicit expressions for the Love numbers to the first subleading order in the deformation parameter, identifying both their running and finite parts. We find that, unlike in the case of nonrotating wormholes, the nonaxisymmetric Love numbers do not reproduce the static scalar Love numbers of a Kerr black hole in the black-hole limit. Finally, we establish a connection between the poles of the static Love numbers and the onset of the ergoregion instability using a low-frequency approximation.
\end{abstract}
\rule{7.7 cm}{.5 pt}\\
\noindent ~~~ {\footnotesize  vagif.tagiev@univ-tours.fr
                               }

\newpage
\pagebreak

\section{Introduction}
\label{sec:StaticKerrLike}

Gravitational-wave astronomy \cite{LIGOScientific:2016sjg, LIGOScientific:2016aoc, KAGRA:2021vkt} allows us to explore the nature, dynamics, and evolution of astrophysical objects while providing a powerful tool for testing General Relativity (GR) \cite{LIGOScientific:2020tif}. Binary systems that eventually merge are particularly suitable for such studies. Their evolution can be divided into three main stages. During the first stage, known as the inspiral phase, the two objects orbit each other and gradually lose energy through the emission of gravitational waves, causing them to approach each other and eventually merge. This is followed by the merger phase, a relatively short stage characterized by strong gravitational fields, making it a strongly relativistic process. After the merger and the formation of a single object, the final stage, known as the ringdown, begins. During this stage, the remnant settles into an equilibrium state while emitting gravitational radiation. The ringdown phase is governed by quasinormal modes (QNMs) \cite{Vishveshwara:1970zz, Nollert:1999ji, Dreyer:2003bv, Berti:2009kk, Konoplya:2011qq}, whose spectrum encodes information about the final object and is independent of the properties of the individual merging objects. This stage is particularly important, as it may shed light on the internal structure of the final object. The appearance of successive bursts following the main gravitational-wave signal (gravitational-wave echoes \cite{Cardoso:2016oxy, Cardoso:2016rao, Hui:2019aox, Abedi:2016hgu}) may indicate a more complex effective potential \cite{Guo:2021enm, Guo:2022umh} or a nontrivial spacetime topology \cite{Solodukhin:2025opw}. However, in the presence of echoes, information about the true QNMs of the final object can only be extracted after a sufficiently large number of subsequent bursts have been observed. 

The inspiral phase is also important. The gravitational interaction between two massive objects not only causes them to approach each other but also gives rise to tidal forces that deform each object. The resulting tidal response modifies the gravitational field and leaves a potentially measurable imprint on the gravitational-wave signal \cite{Flanagan:2007ix, Hinderer:2007mb}. The response of an object to an external tidal field is characterized by quantities known as tidal Love numbers (TLNs). These quantities are sensitive to the internal structure of the object. For instance, the Love numbers of neutron stars strongly depend on the equation of state of nuclear matter \cite{Hinderer:2009ca}. 

Of particular importance are the static Love numbers, which describe the conservative response of a system to a static external tidal field. Four-dimensional GR is special in this respect, since classical black hole solutions exhibit a vanishing conservative tidal response. In other words, they do not undergo conservative deformation in response to an external tidal field. However, while the static Love numbers of the Schwarzschild black hole were shown to vanish shortly after the concept of Love numbers was extended to GR \cite{Binnington:2009bb, Damour:2009vw}, it took about ten years to reach a consensus for Kerr black holes that the conservative part of the Love numbers vanishes for all multipoles \cite{LeTiec:2020spy, LeTiec:2020bos, Charalambous:2021mea}, while a nonzero dissipative contribution for nonaxisymmetric modes remains, encoded in their imaginary part. The appearance of a nonzero dissipative contribution even in the static case (while for the Schwarzschild black hole dissipation arises only when $\omega\neq 0$ \cite{Chia:2020yla}) can be explained by the strong frame-dragging effect near the horizon. This effect introduces an effective frequency for the field, leading to dissipation through the horizon due to its rotation. 

This remarkable vanishing of the conservative Love numbers is related to the existence of a hidden symmetry in four dimensions \cite{Charalambous:2021kcz, Charalambous:2022rre, Sharma:2024hlz, Ghosh:2026vig}. In general, such a property does not hold for other compact objects in GR \cite{Cardoso:2017cfl, Mendes:2016vdr, Pani:2015tga, Chakraborty:2023zed, Mondal:2026mcr, Solodukhin:2026vtz}, for black holes in modified theories of gravity \cite{Cardoso:2018ptl, Barbosa:2025uau, Cano:2025zyk}, in higher-dimensional spacetimes \cite{Chakravarti:2018vlt, Pereniguez:2021xcj, Charalambous:2023jgq, Rodriguez:2023xjd}, or for black holes in a nontrivial environment \cite{Cardoso:2019upw, Cannizzaro:2024fpz, Barbosa:2026qcv}. The observational detection of nonzero conservative Love numbers would therefore provide a smoking-gun signature of compact objects other than black holes or of deviations from the standard predictions of four-dimensional GR. 

Since astrophysical objects generally possess angular momentum, the study of rotating wormholes is of particular interest. In this work, we compute the static tidal Love numbers of the rotating Kerr-like wormhole introduced in \cite{Bueno:2017hyj}, a generalization of the static Damour-Solodukhin (DS) wormhole \cite{Damour:2007ap}, whose dynamical Love numbers were investigated in an earlier work \cite{Solodukhin:2026vtz}. However, in the absence of a complete theory of gravity in which the geometry under consideration could arise, we focus on scalar Love numbers, which can provide a qualitative understanding of the properties that might be expected in observations. 

An important feature of rotating horizonless compact objects containing an ergoregion is the possible emergence of the ergoregion instability \cite{Friedman:1978ygc, Pani:2008bzt, Maggio:2018ivz}, which manifests itself through the existence of QNMs with positive imaginary parts (using the time dependence $e^{-i\omega t}$). This instability arises because the presence of an ergoregion allows energy to be extracted from rotation. However, in the case of a black hole, the horizon acts as a one-way membrane, providing a channel for the absorption of energy and thereby preventing the accumulation of negative-energy perturbations outside the horizon. For horizonless objects, such an absorbing surface is absent, potentially allowing unstable modes to continue growing. It was shown in \cite{Bueno:2017hyj} that the Kerr-like wormhole is subject to this instability. In particular, its QNM spectrum was computed, and it was demonstrated that some modes acquire positive imaginary parts once the rotation parameter exceeds a certain threshold. However, due to the nontrivial topology of the wormhole, which gives rise to an effective potential containing a cavity, these unstable modes grow slowly. Their imaginary parts are therefore very small, resulting in an instability timescale much longer than the characteristic timescale of gravitational-wave echoes. Consequently, even if the instability develops, it does so on timescales much longer than the time required for a signal to propagate through the wormhole throat. This propagation time is expected to depend logarithmically on the deformation parameter of the geometry. Thus, even in the presence of this instability, rotating wormholes remain interesting objects to study. 

The paper is organized as follows. In Section \ref{sec:DifOfTLNs}, we introduce the definition of Love numbers. In Section \ref{sec:maineqrot}, we consider a scalar field propagating in this geometry and present the solution to the static field equation in terms of generalized Heun functions. In Section \ref{sec:staticlovenumbersrot}, we compute the static scalar Love numbers for this geometry. Finally, in Section \ref{sec:resulatofLoveKerrLike}, we discuss important properties of the resulting Love numbers, such as the absence of a well-defined black-hole limit for the nonaxisymmetric Love numbers and the presence of poles, and demonstrate how these poles are related to the existence of the ergoregion instability.

\section{Definition of tidal Love numbers}
\label{sec:DifOfTLNs}
We begin by outlining the basic idea behind tidal Love numbers. We first consider their definition in Newtonian gravity. Consider a spherically symmetric body of mass $M$ placed in an external adiabatic tidal field $U_{\text{ext}}=-\sum_{l=2}^{\infty}\mathcal{E}_{i_{1}\dots i_{l}}x^{i_{1}}\dots x^{i_{l}}$, where $\mathcal{E}_{i_1\dots i_l}$ are its multipole moments. In response to this external field, the body becomes deformed and develops induced multipole moments $I_{i_{1}\dots i_{l}}$. Combining all contributions, we obtain the following total Newtonian potential
\begin{equation}
    U^{\text{N}}=-\dfrac{M}{r}-\sum_{l=2}^{\infty}\sum_{m=-l}^{l}Y_{lm}\left[\mathcal{E}_{lm}r^l-\dfrac{I_{lm}}{r^{l+1}}\right],
    \label{NewtonpotentialDecomp1}
\end{equation}
where we have expanded the potential in spherical harmonics. Since the external field is assumed to be weak and adiabatic, linear response theory implies \cite{Chakrabarti:2013xza} that the induced multipole moments $I_{lm}$ are proportional to the external tidal multipoles
\begin{equation}
    I_{lm}\approx \lambda_{lm}\mathcal{E}_{lm}.
\end{equation}
The proportionality constants are known as the response coefficients. Therefore, the total potential takes the form 
\begin{equation}
    U^{\text{N}}=-\dfrac{M}{r}-\sum_{l=2}^{\infty}\sum_{m=-l}^{l}Y_{lm}\mathcal{E}_{lm}r^l\left[1+k_{lm}\left(\dfrac{R}{r}\right)^{2l+1}\right],
    \label{NewtonpotentialDecomp2}
\end{equation}
where $k_{lm}=-\lambda_{lm}R^{-2l-1}$ are the dimensionless response coefficients, also known as TLNs, and $R$ is a characteristic size of the object. 
Thus, in Newtonian gravity, the TLNs can be obtained by reading off the coefficient of the $r^{-l-1}$ term in the asymptotic expansion of the Newtonian potential \eqref{NewtonpotentialDecomp2}.

In GR, however, the gravitational potential receives relativistic corrections, and the relativistic potential $U^{\text{GR}}=-\frac{1}{2}(1+g_{tt})$ takes the form \cite{Binnington:2009bb, Damour:2009vw, Kol:2011vg, Poisson:2014gka, Yunes:2005ve}
\begin{equation}
    \begin{aligned}
        U^{\text{GR}}=-\dfrac{M}{r}-\sum_{l=2}^{\infty}\sum_{m=-l}^{l}Y_{lm}\mathcal{E}_{lm}r^l
        &\left[\left(1+\sum_{n=1}^{\infty}a_n\left(\dfrac{R}{r}\right)^{n}\right)+\right.
        \\
        &+\left.k_{lm}\left(\dfrac{R}{r}\right)^{2l+1}\left(1+\sum_{n=1}^{\infty}b_n\left(\dfrac{R}{r}\right)^{n}\right)\right].
    \end{aligned}
    \label{GRpotentialDecomp1}
\end{equation}
Here, the first set of coefficients $\{a_n\}$ describes corrections to the external tidal field, while the second set $\{b_n\}$ corresponds to corrections to the induced multipole moments. As this expression shows, the definition of TLNs in GR becomes ambiguous because the relativistic correction $a_{2l+1}$ to the external field can overlap with the coefficients $k_{lm}$. Moreover, this definition is generally coordinate-dependent \cite{Gralla:2017djj}.

A rigorous and coordinate-invariant definition of TLNs is provided by the effective field theory (EFT) approach \cite{Charalambous:2021mea, Goldberger:2004jt, Goldberger:2005cd, Rodriguez:2026iot, Ivanov:2022hlo}. In this framework, the compact object is modeled as a point particle moving along its worldline, while all finite-size effects are encoded in higher-derivative operators. The coefficients of these operators, known as Wilson coefficients, are directly related to the TLNs. Their values are determined by matching the EFT to the corresponding microscopic calculation. Thus, EFT provides an unambiguous and coordinate-independent definition of TLNs.

Another widely used technique for defining TLNs is to treat the angular momentum $l$ as an arbitrary real parameter rather than restricting it to positive integer values \cite{Kol:2011vg, LeTiec:2020bos}. This analytic continuation avoids the ambiguity in separating the $r^{-l-1}$ and $r^{l}$ branches of the solution \eqref{GRpotentialDecomp1}, thereby allowing the TLNs to be read off unambiguously.\footnote{This procedure may also be motivated by EFT. In dimensional regularization, the angular momentum $l$ naturally appears in the combination $\frac{l}{D-3}$, where $D$ is the number of spacetime dimensions.}

In this work, we adopt this technique to define the TLNs of the wormhole under consideration. For simplicity, and because no underlying gravitational theory admitting this wormhole as an exact solution is known, we restrict our analysis to scalar perturbations. The ideas discussed above carry over directly to the scalar case. Although simpler, this setup already captures some qualitative features of tidal response and is expected to provide useful insight into the corresponding gravitational TLNs.\footnote{Strictly speaking, the term Love numbers is often reserved for gravitational perturbations, while the corresponding quantities for a scalar field are referred to as scalar tidal numbers. Throughout this paper, however, we will also refer to the scalar quantities as TLNs.} 

\section{Scalar field equation}
\label{sec:maineqrot}
Let us start with the metric of the rotating Kerr-like wormhole introduced in \cite{Bueno:2017hyj}:
\begin{equation}
    \begin{aligned}
        \text{d}s^2 =
        &-\left(1-\dfrac{2Mr}{\left(1+\lambda^2\right)\Sigma}\right)\text{d}t^2-\dfrac{4aMr\sin^2\theta}{\left(1+\lambda^2\right)\Sigma}\text{d}t\text{d}\phi+\sin^2\theta\left[r^2+a^2+\dfrac{2a^2Mr\sin^2\theta}{\left(1+\lambda^2\right)\Sigma}\right]\text{d}\phi^2+
        \\[5pt]
        &+\dfrac{\Sigma}{\Delta}\text{d}r^2+\Sigma \text{d}\theta^2,
    \end{aligned}
\end{equation}
where $\Sigma=r^2+a^2\cos^2\theta$ and $\Delta=r^2-2Mr+a^2$ are the same as in the Kerr geometry \cite{Kerr:1963ud}. The function $\Delta(r)$ has two roots $r_{\pm}=M\pm\sqrt{M^2-a^2}$. The wormhole geometry has a throat at $r_+$ and it is regular across the throat, as can be verified by introducing a coordinate that covers both universes $\rho=\pm\int\limits_{r=r_+}^r\frac{\text{d}r}{\sqrt{\Delta(r)}}$. We consider a nonextremal wormhole, $|a|<M$, since in the extremal case $|a|=M$ the geometry no longer connects two asymptotically flat universes but instead behaves as an infinitely long tube due to the divergence
\begin{equation}
    \int\dfrac{\text{d}r}{\sqrt{\Delta(r)}}=\ln\left(r-M\right)\xrightarrow{r\to M} -\infty,
\end{equation}
which deserves a separate study. 

Consider a scalar field propagating in this spacetime. Its equation of motion takes the following form
\begin{equation}
    \begin{aligned}
        \nabla_{\mu}\nabla^{\mu}\varphi(x) = 0\Rightarrow
        &-\left[\dfrac{\left(r^2+a^2\right)^2}{\bar{\Delta}}-a^2\sin^2\theta\right]\partial_t^2\varphi(x)-\dfrac{4aMr}{(1+\lambda^2)\bar{\Delta}}\partial_\phi\partial_t\varphi(x)+\left[\dfrac{1}{\sin^2\theta}-\dfrac{a^2}{\bar{\Delta}}\right]\partial_\phi^2\varphi(x)+
        \\[5pt]
        &+\sqrt{\dfrac{\Delta}{\bar{\Delta}}}\partial_r\left(\sqrt{\Delta\bar{\Delta}}\partial_r\varphi(x)\right)+\dfrac{1}{\sin\theta}\partial_{\theta}\left(\sin\theta\partial_\theta\varphi(x)\right)=0,
    \end{aligned}
\end{equation}
where $\bar{\Delta}(r)=r^2-\frac{2M}{1+\lambda^2}r+a^2$. We note that this function is positive everywhere in the physical region $r\in[r_+,\infty)$. As in the case of the scalar-field equation in the Kerr geometry \cite{Carter:1968ks, Teukolsky:1973ha}, this equation admits multiplicative separation of variables. Using the fact that $\partial_t$ and $\partial_\phi$ are Killing vectors, we look for a solution in the following form:
\begin{equation}
    \varphi(x)=\sum_{lm}\int\text{d}\omega e^{-i\omega t+im\phi}R(r)S_{lm}(\theta),
\end{equation}
where the angular functions $S_{lm}(\theta)$ are spheroidal harmonics. The equations for the corresponding functions then take the following form:
\begin{equation}
    \begin{cases}
        \sqrt{\dfrac{\Delta}{\bar{\Delta}}}\partial_r\left(\sqrt{\Delta\bar{\Delta}}\partial_rR(r)\right)+\left[\dfrac{\left(\omega\left(r^2+a^2\right)-am\right)^2}{\bar{\Delta}}-\lambda_{lm}-a^2\omega^2+2\omega am\right]R(r)=0
        \\[5pt]
        \dfrac{1}{\sin\theta}\partial_\theta\left(\sin\theta\partial_\theta S_{lm}\right)+\left(\lambda_{lm}+\omega^2a^2\cos^2\theta-\dfrac{m^2}{\sin^2\theta}\right)S_{lm}=0.
    \end{cases}
    \label{radroteqn}
\end{equation}
The parameter $\lambda_{lm}$ is the separation constant. In general, it does not have a closed-form expression in terms of $\omega$, $a$, $l$ and $m$, and must be determined numerically or perturbatively \cite{Berti:2005gp}. In the scalar case, one can use the following expansion in the parameter $a\omega$: $\lambda_{lm}=l(l+1)+\mathcal{O}(a^2\omega^2)$. Since we consider the static case ($\omega=0$), the angular equation reduces to the associated Legendre equation, and therefore $\lambda_{lm}=l(l+1)$.

In the physical region $r\geq r_+$, the function $\bar{\Delta}(r)$ has no zeros. However, for $|\frac{a}{M}|<\frac{1}{1+\lambda^2}$, there are two distinct real roots, which take the following form:
\begin{equation}
    r_{1,2}=\dfrac{M}{1+\lambda^2}\pm\dfrac{\sqrt{M^2-a^2\left(1+\lambda^2\right)^2}}{1+\lambda^2}.
\end{equation}
At $|\frac{a}{M}|=\frac{1}{1+\lambda^2}$, they merge into a double root, while for $|\frac{1}{1+\lambda^2}|<|\frac{a}{M}|<1$, they become two complex conjugate roots. In the static case ($\omega=0$), for generic parameters $|\frac{a}{M}|<1$ (away from root coalescence), the radial equation \eqref{radroteqn} is a Fuchsian equation with five regular singular points ($r_+$, $r_-$, $r_1$, $r_2$, and $\infty$). This equation can be reduced to a generalized Heun equation by making the following change of variables $z=\frac{r-r_1}{r-r_-}$ and introducing a new radial function $R(z)=\left(1-z\right)^{-l}u(z)$:
\begin{equation}
    \begin{aligned}
        &u''(z)+\left(\dfrac{\gamma}{z}+\dfrac{\delta}{z-1}+\dfrac{\varepsilon_\eta}{z-\eta}+\dfrac{\varepsilon_\mu}{z-\mu}\right)u'(z)+\dfrac{\alpha\beta z^2-\theta_1z-\theta_2}{z(z-1)(z-\eta)(z-\mu)}u(z)=0
        \\[5pt]
        &\alpha=-l+\frac{1}{2},\quad\beta=-l,\quad\gamma=\frac{1}{2},\quad\delta=-2l,\quad\varepsilon_\eta=\frac{1}{2},\quad\varepsilon_\mu=\frac{1}{2},
        \\[5pt]
        &\theta_1=l^2\mu-l\eta+\gamma_r^2m^2\frac{\mu-1}{1-\eta},\quad\theta_2=\mu\eta\frac{l}{2}-\gamma_r^2m^2\frac{\mu-1}{1-\eta}.
    \end{aligned}
    \label{maineqrotDS}
\end{equation}
We have introduced the following notation: $\eta=\frac{r_{+}-r_1}{r_{+}-r_{-}}$, $\mu=\frac{r_{2}-r_1}{r_{2}-r_{-}}$, and $\gamma_r=\frac{a}{r_+-r_-}$. The parameters $\eta$ and $\mu$ correspond to the images of the points $r_+$ and $r_2$, respectively. We are interested in the small-$\lambda$ limit. However, the actual expansion parameter is $\frac{\lambda^2}{1-(\frac{a}{M})^2}$. For our purposes, it is sufficient to assume this parameter to be small, $\frac{\lambda^2}{1-(\frac{a}{M})^2}\ll 1$, which allows us to use the following expansions of $\eta$ and $\mu$ in this parameter:
\begin{equation}
    \eta=\frac{Mr_+}{2\left(M^2-a^2\right)}\lambda^2+\mathcal{O}\left(\dfrac{\lambda^2}{1-\left(\frac{a}{M}\right)^2}\right)^2,\quad \mu=-\dfrac{2\left(M^2-a^2\right)}{Mr_-}\dfrac{1}{\lambda^2}+\mathcal{O}\left(\dfrac{\lambda^2}{1-\left(\frac{a}{M}\right)^2}\right)^0.
\end{equation}
Thus, the parameters $\eta$ and $\mu$ are related to each other at leading order by
\begin{equation}
    \mu=-\dfrac{r_+}{r_-}\dfrac{1}{\eta}+\mathcal{O}(\eta^0).
    \label{muetarelation}
\end{equation}
As the deformation parameter $\lambda^2$ is also assumed to be small, this restriction excludes only near-extremal geometries, leaving a wide range of admissible values of $\frac{a}{M}$. As a consequence of the relation \eqref{muetarelation}, in what follows, we can treat $\eta$ as a small parameter and perform expansions in it. We have chosen the above coordinate transformation to map the points corresponding to the throat and infinity to neighboring singular points, making the subsequent connection procedure more convenient.

All local solutions near the singular points can be expressed in terms of the following function:
\begin{equation}
    \text{HeunG}_5\left(\eta,\mu,\theta_1,\theta_2\right|\left.\alpha,\beta,\gamma,\delta,\epsilon_\eta\right|\left.z\right) = \sum_{k=0}^{\infty}c_{k}z^k.
\end{equation}
The coefficients $c_k$ of this series satisfy a four-term recurrence relation (see Appendix \ref{app:heun5} for details). We have not included $\epsilon_{\mu}$ among the parameters of the function because of the relation $1+\alpha+\beta=\gamma+\delta+\varepsilon_\eta+\varepsilon_\mu$.

To calculate the Love numbers, we need to connect the solutions near the throat $r_+$ and at infinity, which correspond to $z=\eta$ and $z=1$ in the new coordinate, respectively.

Solutions near the throat ($z=\eta$):
\begin{equation}
    \begin{aligned}
        u^{(\eta)}_-(z)
        &=\text{HeunG}_5\Bigg(\dfrac{\eta}{\eta-1},\dfrac{\mu-\eta}{1-\eta},\Theta^{(\eta)-}_1,\Theta^{(\eta)-}_2\Bigg|-l+\frac{1}{2},-l,\frac{1}{2},-2l,\frac{1}{2}\Bigg|\dfrac{z-\eta}{1-\eta}\Bigg)
        \\[5pt]
        u^{(\eta)}_+(z)
        &=(z-\eta)^{\frac{1}{2}}\text{HeunG}_5\Bigg(\dfrac{\eta}{\eta-1},\dfrac{\mu-\eta}{1-\eta}, \Theta^{(\eta)+}_1,\Theta^{(\eta)+}_2\Bigg|-l+1,-l+\dfrac{1}{2},\dfrac{3}{2},-2l,\dfrac{1}{2}\Bigg|\dfrac{z-\eta}{1-\eta}\Bigg)
        \\[5pt]
        \Theta^{(\eta)-}_1
        &=\dfrac{\theta_1-2\eta l\left(l-\frac{1}{2}\right)}{1-\eta},
        \quad\Theta^{(\eta)-}_2=\dfrac{\theta_2+\eta\theta_1-\eta^2l\left(l-\frac{1}{2}\right)}{\left(1-\eta\right)^2}
        \\[5pt]
        \Theta^{(\eta)+}_1
        &=\Theta^{(\eta)-}_1+\dfrac{1}{2}\left[1+\left(\dfrac{1}{2}-2l\right)\dfrac{\mu-2\eta}{1-\eta}\right],\quad \Theta^{(\eta)+}_2=\Theta^{(\eta)-}_2-\dfrac{1}{2}\left[2l\eta\dfrac{\mu-\eta}{(1-\eta)^2}+\dfrac{\mu-2\eta}{2(1-\eta)}\right].
    \end{aligned}
    \label{solurotthroat}
\end{equation}

Solutions at infinity ($z=1$):
\begin{equation}
    \begin{aligned}
        u^{(1)}_-(z)=
        &\left(\dfrac{z-\eta}{1-\eta}\right)^l\text{HeunG}_5\Bigg(\eta,\eta\dfrac{\mu-1}{\mu-\eta},\Theta^{(1)}_1(l),\Theta^{(1)}_2(l)\Bigg|-l+\frac{1}{2},-l,-2l,\frac{1}{2},\frac{1}{2}\Bigg|\eta\dfrac{z-1}{z-\eta}\Bigg)
        \\[5pt]
        u^{(1)}_+(z)=
        &\left(\dfrac{z-\eta}{1-\eta}\right)^{-l-1}\left(1-z\right)^{2l+1}
        \cdot
        \\[5pt]
        &\cdot\text{HeunG}_5\Bigg(\eta,\eta\dfrac{\mu-1}{\mu-\eta},\Theta^{(1)}_1(-l-1),\Theta^{(1)}_2(-l-1)\Bigg|l+\frac{3}{2},l+1, 2l+2,\frac{1}{2},\frac{1}{2}\Bigg|\eta\dfrac{z-1}{z-\eta}\Bigg)
        \\[5pt]
        \Theta^{(1)}_1(l)=
        &-l\eta+l^2\dfrac{\mu+\mu\eta-2\eta}{\mu-\eta}+\gamma_r^2m^2\dfrac{\mu-1}{\mu-\eta},\quad \Theta^{(1)}_2(l)=\dfrac{l\eta\left(1-2l(\mu-1)+(\mu-2)\eta\right)}{2(\mu-\eta)}.
    \end{aligned}
    \label{solrotinf}
\end{equation}
An important point is that the source solution near $z=1$, corresponding to infinity, becomes singular when $l$ is a positive integer (see Appendix \ref{app:renormsourcerot} for details). This is related to the fact that the Frobenius exponents near $z=1$ differ by an integer, leading to a resonant case in which logarithmic terms may appear in the local solutions. To regularize these solutions, as mentioned in Section \ref{sec:DifOfTLNs}, we analytically continue the angular momentum parameter $l$ away from its physical integer values. This will also allow us to separate the source and response parts of the contributions unambiguously. Later, when calculating physical quantities, we will need to return to positive integer values of $l$ by introducing a shift $l\to l-\delta$. This will also allow us to identify the divergences.

Since \eqref{maineqrotDS} describes both universes, the general solution in each universe takes the following form:
\begin{equation}
    R^{\text{(R,L)}}(z)=(1-z)^{-l}\left[A_1^{\text{(R,L)}}u^{(\eta)}_-(z)+A_2^{\text{(R,L)}}u^{(\eta)}_+(z)\right],
\end{equation}
where we have introduced the labels R and L, corresponding to the two universes, and we will call them right and left universes. Now we need to perform the connection procedure between the two solutions. For this purpose, we use recently derived connection formulas for generalized Heun equations \cite{Arnaudo:2025kof}, in particular for the case of five regular singular points. The idea behind the derivation of these formulas was introduced in \cite{Bonelli:2022ten, Bonelli:2021uvf} and uses semiclassical solutions of the BPZ equation together with the AGT correspondence. Since there are no other singular points between $\eta$ and $1$, the connection takes the following form:
\begin{equation}
    u^{(\eta)}_{\pm}(z)=C^{(\eta)+}_{\pm(1)}u^{(1)}_{+}(z)+C^{(\eta)-}_{\pm(1)}u^{(1)}_{-}(z).
\end{equation}
The explicit expressions for the connection coefficients can be found in Appendix \ref{app:connectioncoefRot}. Returning to the original radial variable $r$, we introduce the following functions
\begin{equation}
    \begin{aligned}
        Z^{\text{source}}(r)
        &=\left(1-\dfrac{r_+}{r}\right)^l\text{HeunG}_5\Bigg(\eta,\eta\dfrac{\mu-1}{\mu-\eta},\Theta^{(1)}_1(l),\Theta^{(1)}_2(l)\Bigg|-l+\frac{1}{2}, -l, -2l, \frac{1}{2}, \frac{1}{2}\Bigg|\eta\dfrac{r_+-r_-}{r_+-r}\Bigg)
        \\[5pt]
        Z^{\text{response}}(r)
        &=\left(1-\dfrac{r_+}{r}\right)^{-l-1}\cdot
        \\[5pt]
        &\cdot\text{HeunG}_5\Bigg(\eta,\eta\dfrac{\mu-1}{\mu-\eta},\Theta^{(1)}_1(-l-1),\Theta^{(1)}_2(-l-1)\Bigg|l+\frac{3}{2}, l+1, 2l+2, \frac{1}{2}, \frac{1}{2}\Bigg|\eta\dfrac{r_+-r_-}{r_+-r}\Bigg)
    \end{aligned}
    \label{sourceresponsesplit}
\end{equation}
describing the external tidal field and the response to this field, respectively, including all background-geometry corrections in both cases. To identify these functions, we used the fact that they approach unity as $r\to\infty$ and are transformed into each other under $l\leftrightarrow -l-1$ \cite{Charalambous:2023jgq}. The solutions in the asymptotic regions of both universes can then be written in the following form:
\begin{equation}
    \begin{aligned}
        R^{\text{(R,L)}}(r)=
        &\left(A^{\text{(R,L)}}_1C^{(\eta)-}_{-(1)}+A^{\text{(R,L)}}_2C^{(\eta)-}_{+(1)}\right)\left(\frac{r}{2M}\right)^l\left(\frac{2M}{(1-\eta)(r_+-r_-)}\right)^lZ^{\text{source}}(r)+
        \\
        &+\left(A^{\text{(R,L)}}_1C^{(\eta)+}_{-(1)}+A^{\text{(R,L)}}_2C^{(\eta)+}_{+(1)}\right)\left(\frac{r}{2M}\right)^{-l-1}\left(\frac{2M}{(1-\eta)(r_+-r_-)}\right)^{-l-1}Z^{\text{response}}(r).
    \end{aligned}
\end{equation}

\section{Static scalar Love numbers}
\label{sec:staticlovenumbersrot}
To calculate the static scalar Love numbers of the Kerr-like wormhole, we need to match the two solutions obtained separately for each universe at the throat, since it is the boundary of the physical range of the radial coordinate. To perform this procedure correctly, we rewrite the original equation \eqref{radroteqn} using the following tortoise coordinate, which covers both universes:
\begin{equation}
    \dfrac{\text{d}z_{\ast}}{\text{d}r}=\pm\frac{r^2+a^2}{\sqrt{\Delta\bar{\Delta}}}.
    \label{tortcoordKerrLikeWH}
\end{equation}
Here, the plus sign corresponds to the universe in which the solution was denoted by the label R, while the minus sign corresponds to the universe labeled by the label L, and we set $z_{\ast}(r=r_+)=0$. We also introduce a new function $\Psi(z_{\ast})=\sqrt{r^2+a^2}R(r)$. Then the dynamical equation takes the following form with the effective potential
\begin{equation}
    \begin{aligned}
        \dfrac{\text{d}^2}{\text{d}z_{\ast}^2}\Psi(z_{\ast}) + \left(\omega^2-V(z_{\ast})\right)\Psi(z_{\ast})=0,\quad V(r)=&\dfrac{2\omega am}{r^2+a^2}-\dfrac{a^2m^2}{\left(r^2+a^2\right)^2}+\bar{\Delta}\dfrac{\lambda_{lm}-2\omega am+a^2\omega^2}{\left(r^2+a^2\right)^2}+
        \\[5pt]
        &+\dfrac{2\Delta\bar{\Delta}+r\partial_r\left(\Delta\bar{\Delta}\right)}{2\left(r^2+a^2\right)^3}-\dfrac{3r^2\Delta\bar{\Delta}}{\left(r^2+a^2\right)^4}.
    \end{aligned}
    \label{schrodeqKerrLikeWH}
\end{equation}
We consider the static case, $\omega=0$. Since the potential is continuous and does not contain any delta-function singularities, we impose the following matching conditions on the function $\Psi$:
\begin{equation}
    \begin{cases}
        \Psi^{\text{(R)}}(z_{\ast}=0) = \Psi^{\text{(L)}}(z_{\ast}=0)
        \\[5pt]
        \dfrac{\text{d}}{\text{d}z_{\ast}}\Psi^{\text{(R)}}(z_{\ast}=0) = \dfrac{\text{d}}{\text{d}z_{\ast}}\Psi^{\text{(L)}}(z_{\ast}=0).
    \end{cases}
    \label{matrhingatthethroat}
\end{equation}
These conditions lead to the following relations between the coefficients of the solutions in the two universes: $A^{\text{R}}_1=A^{\text{L}}_1=A_1$ and $A^{\text{R}}_2=-A^{\text{L}}_2=A_2$. These relations between the coefficients can be explained by the smoothness of the wormhole geometry. Indeed, near the throat, the tortoise coordinate and the original radial coordinate $r$ are related by
\begin{equation}
    \begin{gathered}
        z_{\ast}\approx\pm 2
        \dfrac{r^2_++a^2}
        {\sqrt{(r_+-r_-)(r_+-r_1)(r_+-r_2)}}
        \sqrt{r-r_+}
        \Rightarrow
        r-r_+\approx
        \dfrac{(r_+-r_-)(r_+-r_1)(r_+-r_2)}
        {4\left(r^2_++a^2\right)^2}
        z^2_{\ast}\Rightarrow
        \\[5pt]
        z-\eta\approx
        \dfrac{1}{4}\eta\left(1-\eta\right)
        \dfrac{\mu-\eta}{\mu-1}
        \dfrac{(r_+-r_-)^2}{\left(r^2_++a^2\right)^2}
        z^2_{\ast}.
    \end{gathered}
\end{equation}
The first basis solution $u^{(\eta)}_-(z)$ contains only integer powers of $(z-\eta)$ and therefore contains only even powers of $z_{\ast}$ near the throat. The second basis solution $u^{(\eta)}_+(z)$ contains half-integer powers of $(z-\eta)$, which correspond to odd powers of the tortoise coordinate near the throat. Therefore, for the solution of the radial equation to be smooth at the throat, the coefficients of the first basis solution must be the same in both universes, while the coefficients of the second basis solution must have opposite signs.

Now we need to impose the boundary conditions. In the case of black holes, one imposes a regularity condition at the horizon in the static case \cite{Charalambous:2021mea}, since the horizon is one of the boundaries of the physical region. For a wormhole, the boundaries are the two asymptotic infinities of the two universes. In each universe, the solution is a sum of growing and decaying contributions. We use the natural assumption \cite{Cardoso:2017cfl} that the source of the tidal perturbation is localized in one of the universes, so its influence in the other universe should decay at spatial infinity. We assume that the source is located in the right universe. Therefore, the natural boundary condition is the absence of the growing solution in the left universe, which leads to the following relation between the coefficients: $A_1C^{(\eta)-}_{-(1)}-A_2C^{(\eta)-}_{+(1)}=0$. According to the definition of Love numbers given in Section \ref{sec:DifOfTLNs}, they are determined by the ratio between the amplitudes of the response and the source of the tidal deformation. Using the relations between the coefficients, we can rewrite the radial solution for the scalar field in the right universe, where the source is assumed to be localized, in the following form:
\begin{equation}
    \begin{aligned}
        R^{\text{(R)}}(r)=
        &\left(A_1C^{(\eta)-}_{-(1)}+A_2C^{(\eta)-}_{+(1)}\right)\left(\frac{r}{2M}\right)^l\left(\frac{2M}{(1-\eta)(r_+-r_-)}\right)^lZ^{\text{source}}(r)+
        \\
        &+\left(A_1C^{(\eta)+}_{-(1)}+A_2C^{(\eta)+}_{+(1)}\right)\left(\frac{r}{2M}\right)^{-l-1}\left(\frac{2M}{(1-\eta)(r_+-r_-)}\right)^{-l-1}Z^{\text{response}}(r),
    \end{aligned}
    \label{generalsolutionatinfinity}
\end{equation}
and 
\begin{equation}
    k=\dfrac{1}{2}\left(\dfrac{C^{(\eta)+}_{-(1)}}{C^{(\eta)-}_{-(1)}}+\dfrac{C^{(\eta)+}_{+(1)}}{C^{(\eta)-}_{+(1)}}\right)\left(\dfrac{(1-\eta)(r_+-r_-)}{2M}\right)^{2l+1}
    \label{coefkrot}
\end{equation}
is the static scalar Love number of the Kerr-like wormhole.

So far, we have treated the angular momentum parameter $l$ as a noninteger, away from its physical integer values. This has allowed us to separate the source and response contributions unambiguously, without mixing them with additional contributions corresponding to background-geometry corrections to the source. To obtain the physical static scalar Love numbers, we need to restore the positive integer values of $l$. Unfortunately, we cannot simply set $l$ to a positive integer, since the connection coefficients diverge (see Appendix \ref{app:connectioncoefRot} for details), as does the source function (see Appendix \ref{app:renormsourcerot} for details). However, the general solution \eqref{generalsolutionatinfinity} remains free of divergences when $l$ is a positive integer. To treat these singularities carefully, we introduce a shift $l\to l-\delta$, where $l$ is a positive integer and $\delta$ is a parameter that allows us to isolate regular poles in a consistent way. The static Love numbers acquire the following structure:
\begin{equation}
    \begin{aligned}
        k_{\text{Love}}=-\dfrac{1}{\delta}\eta\dfrac{r_+-r_-}{r_+}\dfrac{(l!)^2l(l+1)}{4(2l)!(2l+1)!}\prod_{k=1}^l\left(k^2+4\gamma_r^2m^2\right)\left(\dfrac{r_+-r_-}{2M}\right)^{2l+1}+k^{\text{(finite)}} + \mathcal{O}(\delta).
    \end{aligned}
    \label{divLovenumberrot}
\end{equation}
Note that, in what follows, we will retain terms up to first order in $\eta$. Using the relation between the parameters $\mu$ and $\eta$ \eqref{muetarelation}, we eliminate $\mu$ in favor of $\eta$. In turn, the following divergent contribution can be extracted from the source function (see Appendix \ref{app:renormsourcerot} for details):
\begin{equation}
    \begin{aligned}
       Z^{\text{source}}(r)=
       &\dfrac{1}{\delta}\eta\dfrac{r_+-r_-}{r_+}\dfrac{(l!)^2l(l+1)}{4(2l)!(2l+1)!}\prod_{k=1}^l\left(k^2+4\gamma_r^2m^2\right)\left(\dfrac{r_+-r_-}{2M}\right)^{2l+1}\left(\dfrac{2M}{r}\right)^{2l+1}Z^{\text{response}}(r)+
       \\[5pt]
       &+\mathcal{O}(\delta^0).
    \end{aligned}
\end{equation}
This contribution exactly cancels the divergence in the Love number \eqref{divLovenumberrot}. From the point of view of EFT \cite{Charalambous:2023jgq, Ivanov:2022hlo, Barbosa:2025uau, Cano:2025zyk, Ivanov:2024sds}, Love numbers are described by Wilson coefficients in an effective action that accounts for finite-size effects beyond the point-particle approximation. In this framework, the divergence is interpreted as a manifestation of the running of these coefficients and leads to a classical renormalization-group flow. The corresponding  $\beta$ function takes the following form:
\begin{equation}
    \beta=\Lambda\dfrac{\text{d}}{\text{d}\Lambda}k_{\text{Love}}=\eta\dfrac{r_+-r_-}{r_+}\dfrac{(l!)^2l(l+1)}{2(2l)!(2l+1)!}\prod_{k=1}^l\left(k^2+4\gamma_r^2m^2\right)\left(\dfrac{r_+-r_-}{2M}\right)^{2l+1},
    \label{RGflow}
\end{equation}
where $\Lambda$ is the renormalization scale, which, in the gravitational context, corresponds to an inverse distance scale. The divergence is removed by introducing counterterms into the effective action, which generate a similar relation between the source and the response. The renormalization-group flow equation \eqref{RGflow} leads to the appearance of a contribution to the Love number that depends logarithmically on the scale
\begin{equation}
    k^{\text{(ren.)}}_{\text{Love}}=\eta\dfrac{r_+-r_-}{r_+}\dfrac{(l!)^2l(l+1)}{2(2l)!(2l+1)!}\prod_{k=1}^l\left(k^2+4\gamma_r^2m^2\right)\left(\dfrac{r_+-r_-}{2M}\right)^{2l+1}\ln\dfrac{\Lambda}{\Lambda_0}+k^{\text{(finite)}}.
\end{equation}
The coefficient of the logarithmic running is universal and independent of the choice of reference scale $\Lambda_0$, while the finite part contains a scheme-dependent ambiguity. 

In what follows, we choose the renormalization scales $\Lambda=\frac{1}{r}$ and $\Lambda_0=\frac{1}{2M}$. We also retain the finite part unchanged, since it contains important information about the scalar perturbation. Using the explicit expressions for the connection coefficients (see Appendix \ref{app:connectioncoefRot} for details) and extracting the finite part, we obtain the following expression for the physical static scalar Love numbers of the rotating Kerr-like wormhole:
\begin{equation}
    \begin{aligned}
        k_{\text{Love}}=
        &\dfrac{(l!)^2}{(2l)!(2l+1)!}\prod_{k=1}^l\left(k^2+4\gamma_r^2m^2\right)\left(\dfrac{r_+-r_-}{2M}\right)^{2l+1}\Bigg[-\eta\dfrac{r_+-r_-}{2r_+}l(l+1)\ln\dfrac{r}{2M}+\gamma_rm\cot(2\Phi)+
        \\[5pt]
        &+\eta\Bigg(K_0+K_1\gamma_rm\cot(2\Phi)+\dfrac{K_2}{\sin^2(2\Phi)}\Bigg)\Bigg]+\mathcal{O}\left(\eta^2\right),
    \end{aligned}
    \label{KerrLikeWormholesLoveNumber}
\end{equation}
where we have introduced $\Phi=\gamma_r m\ln\frac{\eta}{4}+\sum_{k=1}^l\arctan\frac{2\gamma_rm}{k}$ and 
\begin{equation}
    \begin{aligned}
        K_0=
        &\dfrac{r_+-r_-}{r_+}\left[\dfrac{l(l+1)}{2}\left(H_l+U+S_1-H_{2l+1}-H_{2l}\right)+\dfrac{2l+1}{4}\right]
        \\[5pt]
        K_1=
        &\dfrac{r_+-r_-}{r_+}\left[\dfrac{2l+1}{2}-l(l+1)\dfrac{\pi}{4\gamma_rm}\coth(2\pi\gamma_rm)\right]-\dfrac{r_++r_-}{r_+}\left(l(l+1)-4\gamma^2_rm^2\right)\left[\dfrac{1}{8\gamma^2_rm^2}+S_0\right]
        \\[5pt]
        &-2l-1
        \\[5pt]
        K_2=
        &-\gamma^2_rm^2\dfrac{r_++r_-}{r_+}+\dfrac{1}{2}\Bigg[\left(l(l+1)-2\gamma_r^2m^2\dfrac{r_++r_-}{r_+}\right)\ln\dfrac{\eta}{4}+\dfrac{r_+-r_-}{r_+}l(l+1)\left(H_l-U\right)+
        \\[5pt]
        &+\dfrac{r_++r_-}{r_+}\left(l(l+1)-4\gamma^2_rm^2\right)S_1\Bigg]
        \\[5pt]
        S_0=
        &\sum_{j=1}^{l}\dfrac{1}{j^2+4\gamma^2_rm^2},\quad S_1=\sum_{j=1}^l\dfrac{j}{j^2+4\gamma^2_rm^2},\quad U=4\gamma^2_rm^2\sum_{j=1}^{\infty}\dfrac{1}{j\left(j^2+4\gamma^2_rm^2\right)},
    \end{aligned}
\end{equation}
where $H_l=\sum_{k=1}^l\frac{1}{k}$ is the harmonic number.

\section{Properties of the static Love numbers}
\label{sec:resulatofLoveKerrLike}
Let us now discuss the result. First, we note that in the limit $\gamma_{r}\to 0$, which corresponds to the nonrotating wormhole limit, the expression reduces to a result analogous to the static Love numbers of the DS wormhole \cite{Solodukhin:2026vtz}
\begin{equation}
    \begin{aligned}
        k^{\text{DS}}_{\text{Love}}
        &=
        \dfrac{(l!)^4}{(2l)!(2l+1)!}\Bigg\{-\eta\dfrac{l(l+1)}{2}\ln\dfrac{r}{2M}+\dfrac{1}{2\left(\ln\frac{\eta}{4}+2H_l\right)}\left(1-\dfrac{\eta}{2}\dfrac{1+(2l+1)\left(\ln\frac{\eta}{4}+2H_l\right)}{\ln\frac{\eta}{4}+2H_l}\right)+
        \\
        &+\eta\dfrac{l(l+1)}{4\left(\ln\frac{\eta}{4}+2H_l\right)}\Bigg[\dfrac{1}{3}\left(\ln\frac{\eta}{4}+2H_l\right)^2+\left(\ln\frac{\eta}{4}+2H_l\right)\left(\ln\frac{\eta}{4}+6H_l-2H_{2l+1}-2H_{2l}\right)-
        \\
        &-2H^{(2)}_l-\dfrac{\pi^2}{3}-\dfrac{2H^{(3)}_l+6\zeta(3)}{3\left(\ln\frac{\eta}{4}+2H_l\right)}\Bigg]+\eta\dfrac{2l+1}{4}\Bigg\},
    \end{aligned}
    \label{DSeWormholesLoveNumber}
\end{equation}
where $H^{(r)}_l=\sum_{k=1}^l\frac{1}{k^r}$ is the generalized harmonic number and $\zeta(z)$ is the Riemann zeta function. Thus, the nonrotating limit of the wormhole correctly reproduces the static scalar Love numbers of the DS wormhole. However, we note important differences between the two results for the static Love numbers. In the limit $\eta\to 0$, corresponding to the black-hole limit, the static Love numbers of the DS wormhole \eqref{DSeWormholesLoveNumber} approach zero logarithmically, thereby reproducing the correct limit of the static Love numbers of a Schwarzschild black hole $k^{\text{(Sch.)}}=0$. However, when $\eta\to 0$, the result for the static Love numbers of the Kerr-like wormhole \eqref{KerrLikeWormholesLoveNumber} for $\gamma_r m\neq 0$ modes not only fails to approach the values of the static Love numbers of a rotating Kerr black hole \cite{LeTiec:2020spy, LeTiec:2020bos, Charalambous:2021mea}
\begin{equation}
    k^{\text{(Kerr)}}=-i\gamma_rm\dfrac{(l!)^2}{(2l)!(2l+1)!}\prod^l_{k=1}\left(k^2+4\gamma^2_rm^2\right)\left(\dfrac{r_+-r_-}{2M}\right)^{2l+1},
    \label{KerrLoveNumbers}
\end{equation}
but does not have a limit at all. This is due to the presence of functions such as $\cot(2\gamma_{r}m\ln\frac{\eta}{4}+\dots)$ and $\sin(2\gamma_{r}m\ln\frac{\eta}{4}+\dots)$ in the expression, which have an oscillatory behavior.

We also note that the static scalar Love numbers of a rotating Kerr black hole \eqref{KerrLoveNumbers} are purely imaginary. This is related to the dissipative nature of the event horizon. Although the field has no explicit time dependence with respect to asymptotic time, the rotation of the horizon leads to a nonzero effective frequency $\tilde{\omega}=-m\Omega_H$ with respect to the horizon generator $\partial_t+\Omega_H\partial_\phi$, even in the static case $\omega=0$. This is a consequence of frame dragging near the horizon. Therefore, dissipation occurs at the horizon due to its rotation, and the imaginary part of the Love numbers reflects both the dissipative properties of the horizon and its rotation. Frame dragging is also present near the throat of a rotating wormhole. However, the throat is not a one-way membrane, so energy can freely propagate from one universe to the other. The regions through which energy can be dissipated in the wormhole geometry are associated with the asymptotic infinities of the two universes. In these regions, frame dragging is strongly suppressed and vanishes at infinity. Therefore, the calculated static Love numbers \eqref{KerrLikeWormholesLoveNumber} are purely real, since no dissipation occurs in this case. When studying the dynamical scalar Love numbers of the DS wormhole \cite{Solodukhin:2026vtz}, we found that the imaginary part of the super-throat Love numbers arises at order $\omega^{2l+1}$. This can be explained by a similar argument: dissipation was present, but only through the asymptotic infinities, which are less efficient dissipative channels than an event horizon.

Another important property is that, at leading order in $\eta$, the Love numbers possess an infinite set of poles (if $\gamma_r m\neq 0$) at
\begin{equation}
    \gamma^{(n)}_rm\ln\dfrac{\eta}{4}+\sum_{k=1}^l\arctan\dfrac{2\gamma^{(n)}_rm}{k}=\dfrac{\pi n}{2},\quad n\in\mathbb{Z}\setminus\{0\}.
    \label{KerrLikeLovepoles}
\end{equation}
The presence of these poles is a consequence of the existence of nontrivial bound solutions with $\omega=0$. Indeed, recalling that the Love number is defined as the ratio between the amplitudes of the decaying $\sim r^{-l-1}$ and growing $\sim r^l$ parts of the solution, a pole corresponds to a situation in which the amplitude of the growing solution vanishes, while the amplitude of the decaying solution remains nonzero. Since the growing solution is associated with the external tidal field, a pole corresponds to the existence of a nontrivial field configuration in the absence of an external field.

\begin{figure}[htbp]
    \centering
    \includegraphics[width=0.7\textwidth]{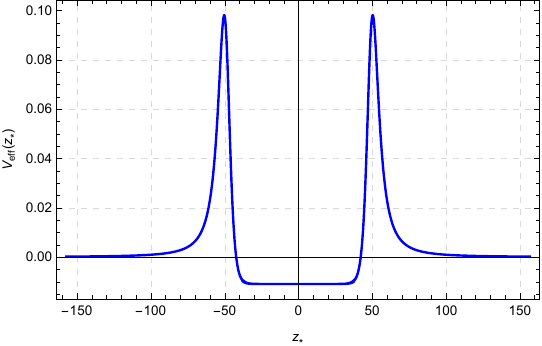}
    \caption{\footnotesize Effective potential \eqref{schrodeqKerrLikeWH} of the Kerr-like wormhole as a function of the tortoise coordinate \eqref{tortcoordKerrLikeWH} for $\omega=0$, $\frac{a}{M}=0.4$, $\lambda=10^{-5}$, $l=1$, and $m=1$.}
    \label{fig:kerrlikepotentialwell}
\end{figure}

The conditions determining the positions of the poles \eqref{KerrLikeLovepoles} are equations for the rotation parameter $\gamma^{(n)}_r$, depending on the deformation parameter $\eta$ and the azimuthal number $m$, at which such bound solutions appear. These nontrivial configurations arise because the effective potential for scalar perturbations possesses a negative potential well near the throat (see Fig.~\ref{fig:kerrlikepotentialwell}). The well can support zero-frequency solutions at discrete values of the rotation parameter. 

This picture also helps us understand why the Love numbers of the Kerr-like wormhole do not possess a well-defined black-hole limit. Indeed, as $\eta\to 0$, the throat becomes increasingly long, but a standing-wave solution can still exist inside it, contributing to the Love numbers. When studying the dynamical Love numbers of the DS wormhole \cite{Solodukhin:2026vtz}, we encountered a similar situation, although in that case the limit existed: the dynamical Love numbers of the Schwarzschild black hole were not recovered in the black-hole limit. However, this was explained by the fact that, although the Love numbers calculated for super-throat modes are the true dynamical Love numbers of the wormhole, as the throat becomes longer, the number of such modes capable of probing the entire geometry tends to zero. Therefore, these modes gradually cease to play a role and are replaced by sub-throat modes.

In the case considered here, static modes always exist and do not disappear in this limit. Indeed, they correspond to modes with an infinite wavelength and therefore can always probe the entire geometry. However, the existence of poles, which is related to the presence of bound states, is also connected to the ergoregion instability, as we will show. In fact, the existence of bound states with $\omega=0$ may signal the presence of an instability, since it may indicate that the perturbation spectrum has no gap separating the two half-planes of the complex $\omega$ plane, allowing modes to move between stable and unstable parts of the spectrum.

\subsection{Heuristic evidence for the ergoregion instability}
\label{sec:evidenceergoreginst}


To investigate the connection between the properties of Love numbers discussed above and the ergoregion instability, we need to return to the original dynamical equation \eqref{radroteqn}. Unlike in the static case, infinity is an irregular singular point, which makes the analysis more complicated. However, we can use a method based on dividing the physical region into a near zone $r_{+}\leq r\ll |\omega|^{-1}$ and a far zone $r\gg r_{+}$. The purpose of this procedure is to turn infinity into a regular singular point within the near-zone approximation. In this case, the large $r$ expansion of the near-zone solution is matched to the far-zone solution in the intermediate zone $r_+\ll r\ll |\omega|^{-1}$, while the behavior of the field in the near zone is preserved. 

Since the far zone describes the effectively flat part of the geometry, the equation there reduces to the dynamical field equation in flat spacetime
\begin{equation}
    \partial_r\left(r^2\partial_rR(r)\right)+\left(\omega^2r^2-l(l+1)\right)R(r)=0.
\end{equation}
Therefore, the general solution has the following form in both universes
\begin{equation}
    R^{\text{(R,L)}}(r)=\sqrt{\dfrac{\pi}{2\omega r}}\left[B^{\text{(R,L)}}_1J_{l+\frac{1}{2}}(\omega r)+B^{\text{(R,L)}}_2(-1)^{l+1}J_{-l-\frac{1}{2}}(\omega r)\right].
    \label{solfarzone}
\end{equation}
Here, $R^{\text{(R)}}(r)$ and $R^{\text{(L)}}(r)$ are solutions in the right and left universes, respectively. Using the known asymptotics of the Bessel functions $J_{\nu}(x)$, we write the solutions in the intermediate zones $r_{+}\ll r\ll |\omega|^{-1}$ in both universes, where they will later be matched to the near-zone solution
\begin{equation}
    R^{\text{(R,L)}}(r)\sim B^{\text{(R,L)}}_1\dfrac{4^l\Gamma(l+1)}{\Gamma(2l+2)}\left(M\omega \right)^l\left(\dfrac{r}{2M}\right)^l-B^{\text{(R,L)}}_2\dfrac{\Gamma(2l+1)}{2\Gamma(l+1)4^l}\left(M\omega\right)^{-l-1}\left(\dfrac{r}{2M}\right)^{-l-1}.
    \label{farzoneintermatch}
\end{equation}

The expansion at infinity in the deep far zone ($|\omega| r\gg 1$) takes the following form in both universes 
\begin{equation}
    R^{\text{(R,L)}}(r)\sim\dfrac{-B_2^{\text{(R,L)}}-iB_1^{\text{(R,L)}}}{2}e^{-i\frac{l\pi}{2}}\dfrac{e^{i\omega r}}{\omega r}+\dfrac{-B_2^{\text{(R,L)}}+iB_1^{\text{(R,L)}}}{2}e^{i\frac{l\pi}{2}}\dfrac{e^{-i\omega r}}{\omega r}.
\end{equation}
The tortoise coordinate \eqref{tortcoordKerrLikeWH} has the following asymptotic relation to the radial coordinate in the right universe: $z_{\ast}\sim r$, and in the left universe: $z_{\ast}\sim -r$. Therefore, the solution can be rewritten in the following form
\begin{equation}
    R^{\text{(R,L)}}(r)\sim\dfrac{-B_2^{\text{(R,L)}}-iB_1^{\text{(R,L)}}}{2}e^{-i\frac{l\pi}{2}}\dfrac{e^{\pm i\omega z_{\ast}}}{\omega r}+\dfrac{-B_2^{\text{(R,L)}}+iB_1^{\text{(R,L)}}}{2}e^{i\frac{l\pi}{2}}\dfrac{e^{\mp i\omega z_{\ast}}}{\omega r}.
\end{equation}
Since we impose purely outgoing boundary conditions at both spatial infinities (QNM boundary conditions), the coefficients must satisfy the following relation
\begin{equation}
    B^{\text{(R,L)}}_2=iB^{\text{(R,L)}}_1.
    \label{conditioninleftuniversedyn}
\end{equation}

As the dynamical Love numbers are defined as the ratio of the amplitudes of the decaying and growing solutions in the right intermediate zone, we have the following relation between the coefficients $B^{\text{(R)}}_i$ and $k_{\text{Love}}$:
\begin{equation}
    k_{\text{Love}}=-\dfrac{B^{\text{(R)}}_2}{B^{\text{(R)}}_1}\dfrac{\Gamma(2l+1)\Gamma(2l+2)}{2^{2l}\Gamma^2(l+1)}\left(2M\omega\right)^{-2l-1}.
\end{equation}
The QNM boundary condition \eqref{conditioninleftuniversedyn} in the left universe is already imposed when calculating the Love numbers, since the source of the external tidal perturbation is assumed to be located only in the right universe. Imposing the QNM boundary condition \eqref{conditioninleftuniversedyn} in the right universe then leads to the following equation for the QNM frequencies in the low-frequency limit:
\begin{equation}
    \dfrac{1}{k_{\text{Love}}(\omega_{\text{QNM}})}=i\dfrac{2^{2l}(l!)^2}{(2l)!(2l+1)!}\left(2M\omega_{\text{QNM}}\right)^{2l+1}.
    \label{QNMequation}
\end{equation}

In a static geometry, such as the Schwarzschild metric, there is essentially only one natural way to introduce the near zone. However, the richer structure of rotating geometries allows for a wider variety of near-zone approximations. A more detailed discussion of this issue can be found in \cite{Hui:2022vbh}. Here, we will use the simplest approach proposed by Starobinsky \cite{Starobinsky:1973aij, Starobinsky:1973aij2}, which consists of the following procedure.

Let us consider the original equation before separating the variables:
\begin{equation}
    \begin{aligned}
        &-\left[\dfrac{\left(r^2+a^2\right)^2}{\bar{\Delta}}-a^2\sin^2\theta\right]\partial_t^2\varphi(x)-\dfrac{2a}{\bar{\Delta}}\left[r^2+a^2-\bar{\Delta}\right]\partial_\phi\partial_t\varphi(x)+\left[\dfrac{1}{\sin^2\theta}-\dfrac{a^2}{\bar{\Delta}}\right]\partial_\phi^2\varphi(x)+
        \\[5pt]
        &+\sqrt{\dfrac{\Delta}{\bar{\Delta}}}\partial_r\left(\sqrt{\Delta\bar{\Delta}}\partial_r\varphi(x)\right)+\dfrac{1}{\sin\theta}\partial_{\theta}\left(\sin\theta\partial_\theta\varphi(x)\right)=0.
    \end{aligned}
\end{equation}
For a nonzero deformation parameter, the terms proportional to $1/\bar{\Delta}$ remain finite throughout the radial physical domain. However, since we consider small deviations from the Kerr geometry, at the throat we have $\bar{\Delta}(r_+)=\frac{2Mr_{+}}{1+\lambda^2}\lambda^2$. Therefore, when approaching the throat, we keep all terms proportional to $1/\bar{\Delta}$, while setting $r\to r_+$ in their numerators. This ensures that any corrections at and near the throat remain subdominant in the low-frequency regime $|\omega| a\leq |\omega| r_{+}\leq |\omega| r\ll 1$. As a result, we obtain the following equation:
\begin{equation}
    \sqrt{\dfrac{\Delta}{\bar{\Delta}}}\partial_r\left(\sqrt{\Delta\bar{\Delta}}\partial_r\varphi(x)\right)+\nabla_S\varphi(x)-\dfrac{1}{\bar{\Delta}}\left[\left(r^2_{+}+a^2\right)\partial_t+a\partial_\phi\right]^2\varphi(x)=0,
\end{equation}
where $\nabla_S$ is the Laplacian on the two-dimensional sphere.

We should note that, although this approximation has useful properties, it also has several important limitations. For example, it was shown in \cite{Charalambous:2021mea} that the near-zone approximation misses a logarithmic running contribution proportional to $am\omega$. This contribution can be recovered using other near-zone approximations \cite{Perry:2023wmm}, although they also have their own limitations. Nevertheless, for our purposes, which are to investigate the possible presence of an instability, this approximation is sufficient for a qualitative analysis. It is also important to recall that any near- and far-zone approximation is used together with a low-frequency approximation $|\omega| r_{+}\ll 1$. However, as discussed in \cite{Solodukhin:2026vtz}, the presence of a long throat introduces an additional distinction between low-frequency modes, dividing them into two subclasses: super-throat and sub-throat modes. Since we are interested in a possible instability arising near $\omega=0$, we will focus only on super-throat modes, which can probe the geometry of the entire wormhole.

Let us now expand the scalar field in frequencies and spherical harmonics 
\begin{equation}
    \varphi(x)=\sum_{lm}\int\text{d}\omega e^{-i\omega t}R(r)Y_{lm}(\theta,\phi).
\end{equation}
The equation for the radial part $R(r)$ then takes the following form:
\begin{equation}
    \sqrt{\dfrac{\Delta}{\bar{\Delta}}}\partial_r\left(\sqrt{\Delta\bar{\Delta}}\partial_rR(r)\right)+\left[\dfrac{\left(\omega\left(r^2_++a^2\right)-am\right)^2}{\bar{\Delta}}-l(l+1)\right]R(r)=0.
\end{equation}
This equation has the same form as the radial equation obtained in the static case, with the only difference being the replacement
\begin{equation}
    \gamma_{r}m\to Q=\gamma_{r}m-\frac{2Mr_+}{r_+-r_-}\omega.
\end{equation}
This means that we can use all the results previously obtained for the connection coefficients (see Appendix \ref{app:connectioncoefRot}) and the solution in the near zone
\begin{equation}
    R^{\text{(R,L)}}(z)=(1-z)^{-l}\left[A_1u^{(\eta)}_-(z)\pm A_2u^{(\eta)}_+(z)\right].
\end{equation}
Here, we have already used the relations between the coefficients of the solutions in the two universes $A_1^{\text{(L)}}=A_1^{\text{(R)}}=A_1$ and $A_2^{\text{(L)}}=-A_2^{\text{(R)}}=-A_2$, as in the static case \eqref{matrhingatthethroat}. The solution in the intermediate zones $r_{+}\ll r\ll |\omega|^{-1}$ takes the form
\begin{equation}
    \begin{aligned}
        R^{\text{(R,L)}}(r)=
        &\left(A_1C^{(\eta)-}_{-(1)}\pm A_2C^{(\eta)-}_{+(1)}\right)\left(\frac{r}{2M}\right)^l\left(\frac{2M}{(1-\eta)(r_+-r_-)}\right)^lZ^{\text{source}}(r)+
        \\
        &+\left(A_1C^{(\eta)+}_{-(1)}\pm A_2C^{(\eta)+}_{+(1)}\right)\left(\frac{r}{2M}\right)^{-l-1}\left(\frac{2M}{(1-\eta)(r_+-r_-)}\right)^{-l-1}Z^{\text{response}}(r)
    \end{aligned}
\end{equation}
in both universes, where the functions $Z^{\text{source}}(r)$ and $Z^{\text{response}}(r)$ are analogous to \eqref{sourceresponsesplit}, with $\gamma_rm$ replaced by $Q$.

To calculate the Love numbers, we now need to match the near- and far-zone solutions in the intermediate zone of one of the universes, which we choose to be the left universe (L). As in the static case, we assume that the source is localized in only one of the two universes, so we must also impose the condition that there is no wave reflected from infinity in the left universe \eqref{conditioninleftuniversedyn}. We then obtain the following expression for the Love numbers calculated from the solution in the intermediate zone in the right universe
\begin{equation}
    k=\left(\dfrac{C^{(\eta)+}_{-(1)}}{C^{(\eta)-}_{-(1)}}\dfrac{\kappa}{1+\kappa}+\dfrac{C^{(\eta)+}_{+(1)}}{C^{(\eta)-}_{+(1)}}\dfrac{1}{1+\kappa}\right)\left(\dfrac{(1-\eta)(r_+-r_-)}{2M}\right)^{2l+1},
\end{equation}
where the coefficient $\kappa$ describes the influence of the far zone of the left universe
\begin{equation}
    \kappa=\dfrac{1-i\left(\omega\left(1-\eta\right)\left(r_+-r_-\right)\right)^{2l+1}\frac{C^{(\eta)+}_{+(1)}}{C^{(\eta)-}_{+(1)}}\frac{2^{2l}\Gamma^2(l+1)}{\Gamma(2l+1)\Gamma(2l+2)}}{1-i\left(\omega\left(1-\eta\right)\left(r_+-r_-\right)\right)^{2l+1}\frac{C^{(\eta)+}_{-(1)}}{C^{(\eta)-}_{-(1)}}\frac{2^{2l}\Gamma^2(l+1)}{\Gamma(2l+1)\Gamma(2l+2)}}.
\end{equation}
We need to keep the leading order in the expansion in $\omega$ of each contribution, both from the near zone (the connection coefficients) and far zone (the coefficient $\kappa$). However, the connection coefficients describing the influence of the near zone depend on $\omega$ through the parameter $Q$. We therefore retain $Q$ without expanding it in $\omega$. On the other hand, the contribution from the far zone appears at order $\omega^{2l+1}$. Taking all these contributions into account, we obtain the following expression for the Love numbers:
\begin{equation}
    \begin{aligned}
        k_{\text{Love}}=\Bigg(\dfrac{(1-\eta)(r_+-r_-)}{2M}&\Bigg)^{2l+1}\left[\dfrac{1}{2}\left(\frac{C^{(\eta)+}_{-(1)}}{C^{(\eta)-}_{-(1)}}+\frac{C^{(\eta)+}_{+(1)}}{C^{(\eta)-}_{+(1)}}\right)+\right.
        \\[5pt]
        &\left.+\dfrac{1}{8}i\left(2\omega\left(1-\eta\right)(r_+-r_-)\right)^{2l+1}\dfrac{\Gamma^2(l+1)}{\Gamma(2l+1)\Gamma(2l+2)}\left(\frac{C^{(\eta)+}_{-(1)}}{C^{(\eta)-}_{-(1)}}-\frac{C^{(\eta)+}_{+(1)}}{C^{(\eta)-}_{+(1)}}\right)^2\right].
    \end{aligned}
    \label{almostdynamicalLoveNumbers}
\end{equation}

Before proceeding, we would like to emphasize that our goal in this section is not to calculate the exact dynamical Love numbers and QNMs, but rather to investigate the possibility of an instability and find some heuristic evidence supporting its existence. As we have already discussed, the near-zone approximation for rotating geometries is not as uniquely defined as in the static case. Therefore, we do not claim that the expressions obtained here represent the exact dynamical Love numbers and QNMs. Nevertheless, these calculations can help us understand the consequences of the appearance of poles.

To evaluate the expression \eqref{almostdynamicalLoveNumbers}, we use the connection formulas given in Appendix \ref{app:connectioncoefRot}, with $\gamma_{r}m$ replaced by $Q$. For simplicity, we will keep only the leading-order contribution and neglect subleading terms of order $\eta$, including the running contribution. After these simplifications, we obtain the following expression:
\begin{equation}
    \begin{aligned}
        k_{\text{Love}}=
        \dfrac{(l!)^2}{(2l)!(2l+1)!}\prod_{k=1}^l
        &\left(k^2+4Q^2\right)
        \left(\dfrac{r_+-r_-}{2M}\right)^{2l+1}Q\Bigg[
        \cot(2\Phi)+
        \\[5pt]
        &+\dfrac{1}{2}i\left(2\omega\left(r_+-r_-\right)\right)^{2l+1}\Bigg(\dfrac{(l!)^2}{(2l)!(2l+1)!}\Bigg)^2\prod_{k=1}^l\left(k^2+4Q^2\right)\dfrac{Q}{\sin^2(2\Phi)}\Bigg],
    \end{aligned}
    \label{dynamicalKerr-like}
\end{equation}
where $\Phi=Q\ln\frac{\eta}{4}+\sum_{k=1}^l\arctan\frac{2Q}{k}$. It is convenient to rewrite this result in terms of a single cotangent:
\begin{equation}
    k_{\text{Love}}=
    \dfrac{(l!)^2}{(2l)!(2l+1)!}\prod_{k=1}^l
    \left(k^2+4Q^2\right)
    \left(\dfrac{r_+-r_-}{2M}\right)^{2l+1}
    Q\cot(2\Phi-i\Gamma),
    \label{KerrLikeDynamicev}
\end{equation}
where we have introduced
\begin{equation}
    \Gamma=\dfrac{1}{2}\left(2\omega\left(r_+-r_-\right)\right)^{2l+1}\Bigg[\dfrac{(l!)^2}{(2l)!(2l+1)!}\Bigg]^2\prod_{k=1}^l\left(k^2+4Q^2\right)Q.
\end{equation}
We note that the resulting expression is analogous to the leading contribution to the static Love numbers \eqref{KerrLikeWormholesLoveNumber}. However, there is one important difference: for nonzero real values of $\omega$, the expression no longer possesses poles.

The equation for the QNM frequencies \eqref{QNMequation} can be rewritten as follows:
\begin{equation}
    \dfrac{1}{\cot\left[2\Phi(\omega_{\text{QNM}})-i\Gamma(\omega_{\text{QNM}})\right]}=i\Gamma(\omega_{\text{QNM}}).
\end{equation}
Note that at $\omega=0$, it reduces to the equation determining the poles of the static Love numbers. Therefore, for a value of the rotation parameter satisfying the condition \eqref{KerrLikeLovepoles}, $\omega=0$ belongs to the QNM spectrum. We can then look for solutions in the vicinity of the poles of the cotangent function $\cot\left[2\Phi(\omega_{\text{QNM}})-i\Gamma(\omega_{\text{QNM}})\right]$, which leads to the following equation
\begin{equation}
    2\Phi(\omega_{\text{QNM}},\gamma_r)-2i\Gamma(\omega_{\text{QNM}})=\pi n,\quad n\in\mathbb{Z}\setminus\{0\}.
\end{equation}
For small $\omega$, a deviation from the equation \eqref{KerrLikeLovepoles} arises, which is compensated by the term $2i\Gamma$. Therefore, it is interesting to study the behavior of $\omega$ near the values $\gamma_r^{(n)}$ corresponding to the poles in the static case.

Let us expand the equation around $\omega=0$ and $\gamma_r^{(n)}$, corresponding to the same value of $n$. We obtain the following equation:
\begin{equation}
    \pi n+2\Phi_{\omega}\left(0,\gamma^{(n)}_r\right)\omega_{\text{QNM}}+2\Phi_{\gamma_r}\left(0,\gamma^{(n)}_r\right)\left(\gamma_r-\gamma^{(n)}_r\right)-ig_n\left(2\omega_{\text{QNM}}\left(r_+-r_-\right)\right)^{2l+1}=\pi n,
\end{equation}
where we have introduced
\begin{equation}
    g_n=\Bigg(\dfrac{(l!)^2}{(2l)!(2l+1)!}\Bigg)^2\prod_{k=1}^l\left(k^2+4\left(\gamma^{(n)}_rm\right)^2\right)\gamma^{(n)}_rm.
\end{equation}
Since the equation contains an imaginary contribution, we look for a complex solution $\omega_{\text{QNM}}=\omega_{\text{Re}}+i\omega_{\text{Im}}$. Separating the real and imaginary parts, assuming $|\omega_{\text{Im}}|\ll|\omega_{\text{Re}}|$, we obtain the following two equations:
\begin{equation}
    \begin{cases}
        \Phi_{\omega}\left(0,\gamma^{(n)}_r\right)\omega_{\text{Re}}+\Phi_{\gamma_r}\left(0,\gamma^{(n)}_r\right)\left(\gamma_r-\gamma^{(n)}_r\right)=0
        \\[5pt]
        2\Phi_{\omega}\left(0,\gamma^{(n)}_r\right)\omega_{\text{Im}}-g_n\left(2\omega_{\text{Re}}\left(r_+-r_-\right)\right)^{2l+1}=0
    \end{cases}.
\end{equation}
From these equations, we obtain:
\begin{equation}
    \omega_{\text{Re}}\sim -\dfrac{\Phi_{\gamma_r}\left(0,\gamma^{(n)}_r\right)}{\Phi_{\omega}\left(0,\gamma^{(n)}_r\right)}\left(\gamma_r-\gamma_r^{(n)}\right),\quad\omega_{\text{Im}}\sim \dfrac{g_n}{2\Phi_{\omega}\left(0,\gamma^{(n)}_r\right)}\left(2\omega_{\text{Re}}\left(r_+-r_-\right)\right)^{2l+1}.
\end{equation}
Since $\Phi=Q\ln\frac{\eta}{4}+\sum_{k=1}^l\arctan\frac{2Q}{k}$, its derivatives at fixed $\eta$ take the following form:
\begin{equation}
    \begin{aligned}
        &\Phi_{\omega}\left(0,\gamma^{(n)}_r\right)=-\left(\ln\dfrac{\eta}{4}+\sum_{k=1}^l\dfrac{2k}{k^2+4\left(\gamma^{(n)}_rm\right)^2}\right)\dfrac{2Mr_+}{r_+-r_-}>0
        \\[5pt]
        &\Phi_{\gamma_r}\left(0,\gamma^{(n)}_r\right)=\left(\ln\dfrac{\eta}{4}+\sum_{k=1}^l\dfrac{2k}{k^2+4\left(\gamma^{(n)}_rm\right)^2}\right)m<0\quad\text{when }m>0,
    \end{aligned}
\end{equation}
since we assume $\eta\ll 1$. Finally, we obtain
\begin{equation}
    \omega_{\text{Re}}\sim\dfrac{m\left(r_+-r_-\right)}{2Mr_+}\left(\gamma_r-\gamma^{(n)}_r\right),\quad \omega_{\text{Im}}\sim \dfrac{g_n}{2\Phi_{\omega}}\left(2\omega_{\text{Re}}\left(r_+-r_-\right)\right)^{2l+1}.
\end{equation}

Let us now consider a fixed value of $n$. For this value, there is a smallest solution of the equation in the static case \eqref{KerrLikeLovepoles}. When $\gamma_r<\gamma_r^{(n)}$, both the real and, consequently, the imaginary parts of $\omega_{\text{QNM}}$ are negative, corresponding to the stable region of the QNM spectrum. However, as the rotation parameter increases and passes through $\gamma_r^{(n)}$, the real part changes sign, and consequently, so does the imaginary part. Thus, the QNM moves into the unstable region of the spectrum. In other words, the poles of the static Love numbers, which correspond to nontrivial bound states with $\omega=0$, determine the critical values of the rotation parameter at which the ergoregion instability arises.

We also note that we can estimate the value of the rotation parameter $a$ at which the first bound state, corresponding to $|n|=1$, appears (for a given pair $l$ and $m$). Let us rewrite the equation \eqref{KerrLikeLovepoles} in the following simpler form:
\begin{equation}
    |\gamma^{(|1|)}_r||m|\mathcal{L}=\pi
\end{equation}
where $\mathcal{L}=2\left|\ln\frac{\eta}{4}+\frac{1}{\gamma^{(|1|)}_rm}\sum_{k=1}^l\arctan\frac{2\gamma^{(|1|)}_rm}{k}\right|$ is the dimensionless effective throat length. The corresponding branch remains stable just below the critical value:
\begin{equation}
    \left(\dfrac{a_{\text{ergo}}}{M}\right)^2=\dfrac{\frac{4\pi^2}{m^2\mathcal{L}^2}}{1+\frac{4\pi^2}{m^2\mathcal{L}^2}},
\end{equation}
where $\mathcal{L}\approx\left|2\ln(\eta/4)+4H_l\right|$. This bound agrees with the result previously obtained in the literature \cite{Bueno:2017hyj}.

\section{Conclusion}

In this work, we studied a static scalar field in the rotating Kerr-like wormhole spacetime \cite{Bueno:2017hyj} and calculated the corresponding tidal Love numbers using recently derived connection formulas for the generalized Heun equation with five regular singular points \cite{Arnaudo:2025kof}. We also identified several important properties of these Love numbers. First, as expected, in the nonrotating limit, they reduce to the corresponding Love numbers of the DS wormhole \eqref{DSeWormholesLoveNumber}. Moreover, as in the case of the DS wormhole \cite{Solodukhin:2026vtz}, the static Love numbers of the Kerr-like wormhole exhibit running, meaning that they depend on the distance scale at which they are measured. However, in the limit $\lambda\to 0$ in which the Kerr black hole should be recovered, we found that the Love numbers of nonaxisymmetric modes $m\neq 0$ do not have a well-defined limit due to the presence of $\ln\frac{\eta}{4}$ inside trigonometric functions. This distinguishes them from the static Love numbers of the DS wormhole, which correctly reproduce the Love numbers of the Schwarzschild black hole in the corresponding limit. 

The absence of a well-defined limit as $\eta\to 0$ is related to another important feature: the existence of an infinite set of poles \eqref{KerrLikeLovepoles} of the Love numbers for each fixed $l$ and $m\neq 0$. These poles determine an infinite set of values of the rotation parameter $\gamma^{(n)}_r$ for which a nontrivial bound solution exists with $\omega=0$. The existence of such bound states can be explained by the structure of the effective potential, which possesses a negative potential well whose depth depends on the rotation parameter. The presence of bound states with $\omega=0$ in the spectrum may signal an instability. To support this statement, we performed a heuristic analysis of the dynamical scalar Love numbers using matched near- and far-zone solutions. We obtained a relation between the dynamical Love numbers and the QNM frequencies and showed that, in the zero-frequency limit, the equation for QNM frequencies reduces to the equation determining the poles of the static Love numbers. Within the approximation considered, we found that both the real and imaginary parts of the QNM frequencies
\begin{equation}
    \omega_{\text{Re}}\sim\text{const}\left(\gamma_r-\gamma^{(n)}_r\right),\quad \omega_{\text{Im}}\sim \text{const}\left(2\omega_{\text{Re}}\left(r_+-r_-\right)\right)^{2l+1},
\end{equation}
with some positive constants, change sign when the rotation parameter crosses a critical value
\begin{equation}
    \gamma^{(n)}_rm\ln\dfrac{\eta}{4}+\sum_{k=1}^l\arctan\dfrac{2\gamma^{(n)}_rm}{k}=\dfrac{\pi n}{2},\quad n\in\mathbb{Z}\setminus\{0\}
\end{equation}
corresponding to a pole of the static Love numbers. Thus, these poles provide information about the onset of the ergoregion instability, which arises due to the presence of an ergoregion. For scalar perturbations, this is associated with the appearance of potential wells in their effective potentials.

Thus, we have shown that, similarly to the static wormhole, the rotating wormhole also possesses nonzero Love numbers. This makes them important quantities to study, as they can help distinguish black holes from other compact objects. However, the static Love numbers of the rotating wormhole can be either arbitrarily small or arbitrarily large, even for very small values of the deformation parameter. This behavior is a consequence of the presence of poles and is controlled by the rotation parameter. Therefore, these results provide additional features that could be relevant to gravitational-wave observations.

\section*{Acknowledgments} 

The author would like to thank S. N. Solodukhin for useful discussions.

\vspace{0.5cm}
\section*{Appendix}
\appendix
\section{Generalized Heun equation with five singular points}\label{app:heun5}

The generalized Heun equation with five singular points has the following form 
\begin{equation}
    \begin{aligned}
        &\dfrac{\text{d}^2}{\text{d}z^2}u(z)+\left(\dfrac{\gamma}{z}+\dfrac{\delta}{z-1}+\dfrac{\epsilon_\eta}{z-\eta}+\dfrac{\epsilon_\mu}{z-\mu}\right)\dfrac{\text{d}}{\text{d}z}u(z)+\dfrac{\alpha\beta z^2-\theta_1 z-\theta_2}{z(z-1)(z-\eta)(z-\mu)}u(z)=0
        \\[5pt]
        &\alpha+\beta+1=\gamma+\delta+\epsilon_\eta+\epsilon_\mu.
    \end{aligned}
    \label{GeneralHeunEquation}
\end{equation}
All its solutions can be written in terms of a function that admits a power-series expansion around $0$, which converges in a disk $|z|<\min(1,|\eta|,|\mu|)$
\begin{equation}
     \text{HeunG}_5\left(\eta,\mu,\theta_1,\theta_2\right|\left.\alpha,\beta,\gamma,\delta,\epsilon_\eta\right|\left.z\right) = \sum_{k=0}^{\infty}c_{k}z^k.
\end{equation}
The coefficients satisfy a recurrence relation 
\begin{gather}
    R_kc_{k+1}+Q_kc_k+P_kc_{k-1}+S_kc_{k-2}=0,\quad c_0=1,\quad c_{-1}=0,\quad c_{-2}=0\nonumber\\
    R_k=\eta\mu (k+1)(k+\gamma)\nonumber\\
    Q_k=\theta_2-k\left(\eta\mu \left(k+\gamma+\delta-1\right)+\eta\left(k+\gamma+\epsilon_\mu-1\right)+\mu\left(k+\gamma+\epsilon_\eta-1\right)\right)\\
    P_k=\theta_1+(k-1)\left(\left(1+\eta+\mu\right)\left(k-1+\alpha+\beta\right)-\delta-\eta\epsilon_\eta-\mu\epsilon_\mu\right)\nonumber\\
    S_k=-(k-2+\alpha)(k-2+\beta)\nonumber
\end{gather}
The recurrence becomes singular if $\gamma$ is a nonpositive integer. The coefficients $c_k$ can be written as 
\begin{equation}
    c_k=\dfrac{\Delta_k}{\prod_{j=0}^{k-1}R_j} = \dfrac{\Gamma(\gamma)\Delta_k}{\eta^k\mu^k\Gamma(\gamma+k)k!}
    \label{coefheun5}
\end{equation}
where $\Delta_k$ satisfies a recurrence relation
\begin{equation}
    \begin{aligned}
        &\Delta_k=-Q_{k-1}\Delta_{k-1}-P_{k-1}R_{k-2}\Delta_{k-2}-S_{k-1}R_{k-2}R_{k-3}\Delta_{k-3},
        \\[5pt] 
        &\Delta_0=1,\quad\Delta_{-1}=0,\quad\Delta_{-2}=0.
    \end{aligned}
    \label{recurrenceHeun5}
\end{equation}




The equation \eqref{GeneralHeunEquation} can be brought into normal form
\begin{equation}
    \begin{aligned}
        \psi''(x)&+\Bigg(\dfrac{\delta_0}{x^2}+\dfrac{\delta_1}{(x-1)^2}+\dfrac{\delta_{\eta}}{(x-\eta)^2}+\dfrac{\delta_{\mu}}{(x-\mu)^2}+\dfrac{\delta_{\infty}-\delta_0-\delta_1-\delta_{\eta}-\delta_{\mu}}{x(x-1)}+\dfrac{(\eta-1)u_{\eta}}{x(x-1)(x-\eta)}+
        \\[5pt]
        &+\dfrac{(\mu-1)u_{\mu}}{x(x-1)(x-\mu)}\Bigg)\psi(x)=0
        \\
        \psi(x)&=x^{\gamma/2}(x-1)^{\delta/2}(x-\eta)^{\epsilon_{\eta}/2}(x-\mu)^{\epsilon_{\mu}/2}u(x),\quad\delta_i=\dfrac{1}{4}-a^2_i,
    \end{aligned}
    \label{normalform}
\end{equation}
where 

\begin{equation}
    \begin{aligned}
        &a_0=\frac{1-\gamma}{2},\quad a_1=\frac{1-\delta}{2},\quad a_{\eta}=\frac{1-\epsilon_{\eta}}{2},\quad a_{\mu}=\frac{1-\epsilon_{\mu}}{2},\quad a_{\infty}=\frac{\alpha-\beta}{2}
        \\[5pt]
        &u_\eta=\dfrac{2\theta_2+2\eta\theta_1+\mu\gamma\epsilon_\eta-\eta\epsilon_\eta\left(\gamma+\mu(\gamma+\delta)+\epsilon_\mu\right)+\eta^2\left(-2\alpha\beta+\epsilon_\eta(\gamma+\delta+\epsilon_\mu)\right)}{2(\eta-1)(\mu-\eta)}
        \\
        &u_\mu=\dfrac{2\theta_2+2\mu\theta_1+\eta\gamma\epsilon_\mu-\mu\epsilon_\mu\left(\gamma+\eta(\gamma+\delta)+\epsilon_\eta\right)+\mu^2\left(-2\alpha\beta+\epsilon_\mu(\gamma+\delta+\epsilon_\eta)\right)}{2(\mu-1)(\eta-\mu)}.
    \end{aligned}
    \label{uinHeun5}
\end{equation}

\section{Connection coefficients for the rotating Kerr-like wormhole}\label{app:connectioncoefRot}

The connection formulas $C^{(\eta)\pm}_{\pm(1)}$ \cite{Arnaudo:2025kof} for a particular choice of the two remaining unfixed singular points $|\eta|\ll 1$ and $|\mu|\gg 1$ have the following form:
\begin{equation}
    \begin{aligned}
        C^{(\eta)\theta_1}_{\theta(1)}=
        &\eta^{\frac{1}{2}-a_0+\theta a_\eta}(1-\eta)^{a_\eta-a_1}\left(\dfrac{\mu-\eta}{\mu-1}\right)^{\frac{1}{2}-a_\mu}e^{\frac{\theta}{2}\partial_{a_\eta}F\left(\frac{1}{\mu},\eta\right)-\frac{\theta_1}{2}\partial_{a_1}F\left(\frac{1}{\mu},\eta\right)}\cdot
        \\
        &\cdot\left(\sum_{\sigma=\pm}M_{\theta\sigma}(a_\eta,b_1,a_0)M_{(-\sigma)\theta_1}(b_1,a_1,b_2)\eta^{\sigma b_1}e^{-\frac{\sigma}{2}\partial_{b_1}F\left(\frac{1}{\mu},\eta\right)}\right)
    \end{aligned}
    \label{connectionrot}
\end{equation}
where 
\begin{equation}
    M_{\theta_1\theta_2}(a,b,c)=\frac{\Gamma(1+2\theta_1a)\Gamma(-2\theta_2b)}{\Gamma(\frac{1}{2}+\theta_1a-\theta_2b+c)\Gamma(\frac{1}{2}+\theta_1a-\theta_2b-c)},
    \label{connectioncomponentM}
\end{equation}
and $a_0=\dfrac{1}{2}(1-\gamma)$, $a_1=\frac{1}{2}(1-\delta)$, $a_\eta=\frac{1}{2}(1-\epsilon_\eta)$, $a_\mu=\frac{1}{2}(1-\epsilon_\mu)$, $a_{\infty}=\frac{1}{2}(\alpha-\beta)$. The function $F\left(\frac{1}{\mu},\eta\right)$ has the following form
\begin{equation}
    \begin{aligned}
        F\left(\dfrac{1}{\mu},\eta\right) 
        &=\eta\dfrac{\left(\frac{1}{4}-b_1^2-a_\eta^2+a_0^2\right)\left(\frac{1}{4}-b_1^2-a_1^2+b_2^2\right)}{\frac{1}{2}-2b_1^2}+\frac{1}{\mu}\dfrac{\left(\frac{1}{4}-b_2^2-a_\mu^2+a_{\infty}^2\right)\left(\frac{1}{4}-b_2^2-a_1^2+b_1^2\right)}{\frac{1}{2}-2b_2^2}+
        \\
        &+\mathcal{O}(\eta^2,\mu^{-2},\eta/\mu)
    \end{aligned}
\end{equation}
and the parameters $b_1$ and $b_2$ can be found from the following equations
\begin{gather}
    u_\eta=-\dfrac{1}{4}-b_1^2+a_0^2+a_\eta^2+\eta\partial_\eta F\left(\frac{1}{\mu},\eta\right)\nonumber
    \\
    u_\mu=-\dfrac{1}{4}+b_2^2-a_{\infty}^2+a_\mu^2+\mu\partial_\mu F\left(\frac{1}{\mu},\eta\right)
    \label{b1b2eqrot}
\end{gather}
where $u_\eta$ and $u_\mu$ are certain combinations \eqref{uinHeun5} of the parameters of the equation. It is worth noting that all parameters listed above ($a_0$, $a_1$, $a_\eta$, $a_\mu$, $a_{\infty}$, $u_{\eta}$, $u_\mu$) arise in the normal form of the differential equation (see Appendix \ref{app:heun5} for details). 

In our case \eqref{maineqrotDS}, the parameters take the following values
\begin{gather}
    a_0=\dfrac{1}{4},\quad a_1=\dfrac{1+2l}{2},\quad a_\eta=\dfrac{1}{4},\quad a_\mu=\dfrac{1}{4},\quad a_{\infty}=\dfrac{1}{4}\nonumber
    \\[5pt]
    u_\eta=l(l+1)-\frac{1}{4}+\dfrac{\gamma_r^2m^2-l(l+1)}{1-\eta}-\dfrac{\gamma_r^2m^2}{\mu-\eta}+\dfrac{\mu}{8\left(\mu-\eta\right)},\hspace{1.5mm} u_\mu=-\frac{1}{8}-\dfrac{\gamma_r^2m^2}{1-\eta}+\dfrac{\gamma_r^2m^2}{\mu-\eta}-\dfrac{\mu}{8\left(\mu-\eta\right)}
    \label{parametersrot}
\end{gather}
One can use \eqref{b1b2eqrot} with \eqref{parametersrot} to find the expressions for $b_1^2$ and $b_2^2$ to first order in $\eta$ (we recall that $\mu=-\frac{r_+}{r_-}\frac{1}{\eta}+\mathcal{O}(\eta^0)$).
\begin{equation}
    \begin{aligned}
        &b_1^2=-\gamma_r^2m^2+\dfrac{\eta}{2}\underbrace{\left(l(l+1)-2\gamma_r^2m^2\dfrac{r_++r_-}{r_+}\right)}_{B_1}
        \\
        &b_2^2=-\gamma_r^2m^2+\dfrac{\eta}{2}\underbrace{\left(\dfrac{r_-}{r_+}l(l+1)-2\gamma_r^2m^2\dfrac{r_++r_-}{r_+}\right)}_{B_2}.
    \label{b1b2parrot}
    \end{aligned}
\end{equation}
Using the connection formulas \eqref{connectionrot}, we obtain the following expression
\begin{equation}
    \dfrac{C^{(\eta)+}_{\pm(1)}}{C^{(\eta)-}_{\pm(1)}} = e^{-\partial_{a_{1}}F\left(\frac{1}{\mu},\eta\right)}\dfrac{\sum_{\sigma=\pm}M_{\pm\sigma}(a_\eta,b_1,a_0)M_{(-\sigma)+}(b_1,a_{1},b_2)\eta^{\sigma b_1}e^{-\frac{\sigma}{2}\partial_{b_1}F\left(\frac{1}{\mu},\eta\right)}}{\sum_{\sigma=\pm}M_{\pm\sigma}(a_\eta,b_1,a_0)M_{(-\sigma)-}(b_1,a_{1},b_2)\eta^{\sigma b_1}e^{-\frac{\sigma}{2}\partial_{b_1}F\left(\frac{1}{\mu},\eta\right)}}.
\end{equation}
Then, using \eqref{connectioncomponentM} and the following properties of the gamma function
\begin{equation}
    \dfrac{\Gamma(2x)}{\Gamma(x)\Gamma\left(\frac{1}{2}+x\right)} = \dfrac{1}{2\sqrt{\pi}}4^x,\quad \dfrac{\Gamma(2x)}{\Gamma(1+x)\Gamma\left(\frac{1}{2}+x\right)} = \dfrac{1}{2\sqrt{\pi}x}4^x,
\end{equation}
we find
\begin{equation}
    \begin{aligned}
        &\dfrac{C^{(\eta)+}_{-(1)}}{C^{(\eta)-}_{-(1)}} = e^{-\partial_{a_{1}}F\left(\frac{1}{\mu},\eta\right)}\dfrac{\Gamma(-2l-1)}{\Gamma(2l+1)}\dfrac{\sum_{\sigma=\pm}\left(\frac{\eta}{4}\right)^{\sigma b_1}e^{-\frac{\sigma}{2}\partial_{b_1}F\left(\frac{1}{\mu},\eta\right)}\dfrac{\Gamma(1-2\sigma b_1)}{\Gamma(-l+b_2-\sigma b_1)\Gamma(-l-b_2-\sigma b_1)}}{\sum_{\sigma=\pm}\left(\frac{\eta}{4}\right)^{\sigma b_1}e^{-\frac{\sigma}{2}\partial_{b_1}F\left(\frac{1}{\mu},\eta\right)}\dfrac{\Gamma(1-2\sigma b_1)}{\Gamma(l+1+b_2-\sigma b_1)\Gamma(l+1-b_2-\sigma b_1)}}
        \\[5pt]
        &\dfrac{C^{(\eta)+}_{+(1)}}{C^{(\eta)-}_{+(1)}} = e^{-\partial_{a_{1}}F\left(\frac{1}{\mu},\eta\right)}\dfrac{\Gamma(-2l-1)}{\Gamma(2l+1)}\dfrac{\sum_{\sigma=\pm}\sigma\left(\frac{\eta}{4}\right)^{\sigma b_1}e^{-\frac{\sigma}{2}\partial_{b_1}F\left(\frac{1}{\mu},\eta\right)}\dfrac{\Gamma(1-2\sigma b_1)}{\Gamma(-l+b_2-\sigma b_1)\Gamma(-l-b_2-\sigma b_1)}}{\sum_{\sigma=\pm}\sigma\left(\frac{\eta}{4}\right)^{\sigma b_1}e^{-\frac{\sigma}{2}\partial_{b_1}F\left(\frac{1}{\mu},\eta\right)}\dfrac{\Gamma(1-2\sigma b_1)}{\Gamma(l+1+b_2-\sigma b_1)\Gamma(l+1-b_2-\sigma b_1)}}.
    \end{aligned}
    \label{covercrot}
\end{equation}
Since we are interested in terms of first order in $\eta$, we have to expand the following expression in $\eta$, where the dependence on $\eta$ is contained in $b_1$ and $b_2$ ($-\frac{\sigma}{2}\partial_{b_1}F\left(\frac{1}{\mu},\eta\right) = \frac{\sigma}{2}b_1\eta\frac{r_++r_-}{r_+} = i\sigma \eta\frac{\gamma_rm}{2}\frac{r_++r_-}{r_+}$)
\begin{equation}
    \begin{aligned}
        &\left(\dfrac{\eta}{4}\right)^{\sigma b_1(\eta)}\dfrac{e^{-\frac{\sigma}{2}\partial_{b_1}F(\frac{1}{\mu},\eta)}\Gamma(1-2\sigma b_1(\eta))}{\Gamma(x+b_2(\eta)-\sigma b_1(\eta))\Gamma(x-b_2(\eta)-\sigma b_1(\eta))}=\left(\dfrac{\eta}{4}\right)^{i\sigma\gamma_r m}\dfrac{\Gamma(1-2i\sigma\gamma_r m)}{\Gamma(x)\Gamma(x-2i\sigma\gamma_r m)}\Bigg[1+
        \\[5pt]
        &+\sigma \eta\dfrac{i\gamma_r m}{2}\dfrac{r_++r_-}{r_+}+\sigma \dfrac{\eta}{4i\gamma_r m}\Bigg\{B_1\left(\ln\dfrac{\eta}{4}+\psi(x)-2\psi(1-2i\sigma\gamma_r m)+\psi(x-2i\sigma\gamma_r m)\right)-
        \\
        &-B_2\Big(\psi(x)-\psi(x-2i\sigma\gamma_r m)\Big)\Bigg\}\Bigg].
    \end{aligned}
\end{equation}
We substitute this expression into \eqref{covercrot} and expand to first order in $\eta$. We then set $l$ to be a positive integer. Since the numerators of both ratios in Eq.~\eqref{covercrot} contain $x=-l$, a singularity appears. Therefore, we regularize the expressions using the shift $l\rightarrow l-\delta$, which allows us to isolate the divergent and finite parts
\begin{equation}
    \begin{aligned}
        \dfrac{C^{(\eta)+}_{-(1)}}{C^{(\eta)-}_{-(1)}}
        &=P_l\Bigg\{-\dfrac{1}{\delta}\eta\dfrac{(B_1-B_2)}{4i\gamma_r m}+i\tan(\Phi)\left(1+\dfrac{\eta}{2}(2l+1)\dfrac{r_+-r_-}{r_+}\right)+\eta\dfrac{(B_1-B_2)}{4i\gamma_rm}\mathcal{H}_l+
        \\[5pt]
        &+\dfrac{\eta}{2\cos\Phi}\sum_{\sigma=\pm}e^{i\sigma\Phi}\Bigg[\sigma A_\sigma-i D_\sigma\tan\Phi+\dfrac{(B_1-B_2)}{4i\gamma_rm}H_\sigma\Bigg]\Bigg\}
        \\[5pt]
        \dfrac{C^{(\eta)+}_{+(1)}}{C^{(\eta)-}_{+(1)}}
        &=P_l\Bigg\{-\dfrac{1}{\delta}\eta\dfrac{(B_1-B_2)}{4i\gamma_r m}-i\cot(\Phi)\left(1+\dfrac{\eta}{2}(2l+1)\dfrac{r_+-r_-}{r_+}\right)+\eta\dfrac{(B_1-B_2)}{4i\gamma_rm}\mathcal{H}_l+
        \\[5pt]
        &+\dfrac{\eta}{2i\sin\Phi}\sum_{\sigma=\pm}e^{i\sigma\Phi}\Bigg[A_\sigma+i \sigma D_\sigma\cot\Phi+\dfrac{(B_1-B_2)}{4i\gamma_rm}H_\sigma\Bigg]\Bigg\},
    \end{aligned}
\end{equation}
where
\begin{equation}
    \begin{aligned}
        P_l
        &=-\dfrac{\Gamma(-2l-1)\Gamma(l+1)\Gamma(l+1+2i\gamma_r m)}{\Gamma(2l+1)\Gamma(-l)\Gamma(-l+2i\gamma_r m)},
        \\[3pt]
        A_\sigma
        &=\sigma\dfrac{i\gamma_r m}{2}\dfrac{r_++r_-}{r_+}+\dfrac{\sigma}{4i\gamma_r m}\Bigg\{B_1\left(\ln\dfrac{\eta}{4}+\psi(l+1)-2\psi(1-2i\sigma\gamma_r m)+\psi(-l-2i\sigma\gamma_r m)\right)-
        \\
        &-B_2\Big(\psi(l+1)-\psi(-l-2i\sigma\gamma_r m)\Big)\Bigg\},\hspace{1.5mm}H_\sigma=\psi(-l-2i\sigma\gamma_rm)+\psi(l+1-2i\sigma\gamma_r m)
        \\[3pt]
        D_\sigma
        &=\sigma\dfrac{i\gamma_r m}{2}\dfrac{r_++r_-}{r_+}+\dfrac{\sigma}{4i\gamma_r m}\Bigg\{B_1\left(\ln\dfrac{\eta}{4}+\psi(l+1)-2\psi(1-2i\sigma\gamma_r m)+\psi(l+1-2i\sigma\gamma_r m)\right)-
        \\
        &-B_2\Big(\psi(l+1)-\psi(l+1-2i\sigma\gamma_r m)\Big)\Bigg\},\hspace{1.5mm}\mathcal{H}_l=\dfrac{2l+1}{l(l+1)}+2\psi(l+1)-2\psi(2l+2)-2\psi(2l+1),
    \end{aligned}
    \label{ratio2rot}
\end{equation}
where $\Phi=\gamma_rm\ln\frac{\eta}{4}+\sum_{k=1}^{l}\arctan\frac{2\gamma_rm}{k}$.

\section{Regularization of the function $Z^{\text{source}}(r)$ for the Kerr-like wormhole}\label{app:renormsourcerot}

The function $Z^{\text{source}}(r)$ has a singularity when $l$ is a positive integer (see Appendix \ref{app:heun5} for details). To handle this, we split the series into two sums
\begin{equation}
    \begin{aligned}
        Z^{\text{source}}(r)=
        &\left(1-\dfrac{r_+}{r}\right)^l\text{HeunG}_5\Bigg(\eta,\eta\dfrac{\mu-1}{\mu-\eta},\Theta^{(1)}_1(l),\Theta^{(1)}_2(l)\Bigg|-l+\frac{1}{2}, -l, -2l, \frac{1}{2}, \frac{1}{2}\Bigg|\eta\dfrac{r_+-r_-}{r_+-r}\Bigg) = 
        \\[5pt]
        =&\left(1-\dfrac{r_+}{r}\right)^l\sum_{k=0}^{2l}\dfrac{\Gamma(-2l)\Delta_k}{\left(\eta\frac{\mu-1}{\mu-\eta}\right)^k\Gamma(-2l+k)k!}\left(\dfrac{r_+-r_-}{r_+-r}\right)^k+
        \\[5pt]
        &+\left(1-\dfrac{r_+}{r}\right)^{l}\sum_{k=2l+1}^{\infty}\dfrac{\Gamma(-2l)\Delta_k}{\left(\eta\frac{\mu-1}{\mu-\eta}\right)^k\Gamma(-2l+k)k!}\left(\dfrac{r_+-r_-}{r_+-r}\right)^k.
    \end{aligned}
    \label{sumrot}
\end{equation}
The coefficients $\Delta_k$ satisfy the following recurrence relation \eqref{recurrenceHeun5}
\begin{equation}
    \begin{aligned}
        &\Delta_k=-Q_{k-1}\Delta_{k-1}-P_{k-1}R_{k-2}\Delta_{k-2}-S_{k-1}R_{k-2}R_{k-3}\Delta_{k-3},
        \quad\Delta_0=1,\quad\Delta_{-1}=0,\quad\Delta_{-2}=0
        \\[5pt]
        &Q_k=-l^2\eta\dfrac{\mu-1}{\mu-\eta}+\dfrac{1}{2}l\left(\eta-\eta\dfrac{\mu-1}{\mu-\eta}+\eta^2\dfrac{\mu-1}{\mu-\eta}\right)-k\left(k-2l-\dfrac{1}{2}\right)\left(\eta+\eta\dfrac{\mu-1}{\mu-\eta}+\eta^2\dfrac{\mu-1}{\mu-\eta}\right)
        \\[5pt]
        &P_k=-l\eta+l^2\left(1+\eta\dfrac{\mu-1}{\mu-\eta}\right)+\gamma_r^2m^2\dfrac{\mu-1}{\mu-\eta}+(k-1)(k-1-2l)\left(1+\eta+\eta\dfrac{\mu-1}{\mu-\eta}\right)
        \\[5pt]
        &S_k=-\left(k-l-\dfrac{3}{2}\right)\left(k-2-l\right).
    \end{aligned}
\end{equation}
Since the denominator in the series \eqref{sumrot} still contains $\eta\frac{\mu-1}{\mu-\eta}$, we define $\hat{\Delta}_k=\Delta_k/\left(\eta\frac{\mu-1}{\mu-\eta}\right)^k$. We rewrite the recurrence relation for $\hat{\Delta}_k$ in the form
\begin{equation}
    \begin{aligned}
        &\hat{\Delta}_k=-Q_{k-1}\left(\eta\frac{\mu-1}{\mu-\eta}\right)^{-1}\hat{\Delta}_{k-1}-P_{k-1}R_{k-2}\left(\eta\frac{\mu-1}{\mu-\eta}\right)^{-2}\hat{\Delta}_{k-2}-S_{k-1}R_{k-2}R_{k-3}\left(\eta\frac{\mu-1}{\mu-\eta}\right)^{-3}\hat{\Delta}_{k-3}
        \\[5pt]
        &\hat{\Delta}_0=1,\quad\hat{\Delta}_{-1}=0,\quad\hat{\Delta}_{-2}=0.
    \end{aligned}
\end{equation}
 After some algebraic manipulations, one can obtain the following form of this recurrence relation
\begin{equation}
    \begin{aligned}
        &\hat{\Delta}_k-\left(\hat{Q}_{k-1}+\hat{R}_{k-2}\right)\hat{\Delta}_{k-1}+\hat{R}_{k-2}\Bigg(\hat{P}_{k-1}\left(\eta-1+\dfrac{\mu-\eta}{\mu-1}\right)+\hat{Q}_{k-2}+\gamma_r^2m^2+
        \\
        &+\left((k-2)(k-2-2l)-l\right)\dfrac{(1-\eta)^2}{1-\mu}\Bigg)\hat{\Delta}_{k-2}-\eta\dfrac{\mu-\eta}{\mu-1}\hat{P}_{k-2}\hat{R}_{k-2}\hat{R}_{k-3}\hat{\Delta}_{k-3}=0
        \\[5pt]
        &\hat{Q}_k=l^2-\dfrac{1}{2}l\left(\eta-1+\dfrac{\mu-\eta}{\mu-1}\right)+k\left((k-1-2l)\left(\eta+\dfrac{\mu-\eta}{\mu-1}\right)+1+\dfrac{1}{2}\left(\eta-1+\dfrac{\mu-\eta}{\mu-1}\right)\right)
        \\
        &\hat{R}_k=(k+1)(k-2l),\quad\hat{P}_k=(k-1-l)\left(k-l-\dfrac{1}{2}\right).
    \end{aligned}
    \label{recurrenceRot}
\end{equation}
Retaining terms to first order in $\eta$, we obtain (recall that $\mu=-\frac{r_+}{r_-}\frac{1}{\eta}+\mathcal{O}(\eta^0)$)
\begin{equation}
    \begin{aligned}
        &\hat{\Delta}_k-\left(\hat{Q}_{k-1}+\hat{R}_{k-2}\right)\hat{\Delta}_{k-1}+\hat{R}_{k-2}\Bigg(\hat{P}_{k-1}\eta\dfrac{r_+-r_-}{r_+}+\hat{Q}_{k-2}+\gamma_r^2m^2+
        \\
        &+\left((k-2)(k-2-2l)-l\right)\dfrac{r_-}{r_+}\eta\Bigg)\hat{\Delta}_{k-2}-\eta\hat{P}_{k-2}\hat{R}_{k-2}\hat{R}_{k-3}\hat{\Delta}_{k-3}=0
        \\
        &\hat{Q}_k=l^2-\dfrac{1}{2}l\eta\dfrac{r_+-r_-}{r_+}+k\left((k-1-2l)\left(1+\eta\dfrac{r_+-r_-}{r_+}\right)+1+\dfrac{1}{2}\eta\dfrac{r_+-r_-}{r_+}\right)
        \\
        &\hat{R}_k=(k+1)(k-2l),\quad\hat{P}_k=(k-1-l)\left(k-l-\dfrac{1}{2}\right).
    \end{aligned}
    \label{linearrecurrencerelation}
\end{equation}

We are interested in the first order in $\eta$ and will therefore look for the coefficient in the following form $\hat{\Delta}_n=\hat{\Delta}^{(0)}_n+\eta\hat{\Delta}^{(1)}_n$. However, instead of solving the four-term recurrence relation \eqref{linearrecurrencerelation}, which would lead to an inhomogeneous equation at first order, we will use a different method. Let us consider the equation for the function
\begin{equation}
    u(y)=\text{HeunG}_5\Bigg(\eta,\eta\dfrac{\mu-1}{\mu-\eta},\Theta^{(1)}_1(l),\Theta^{(1)}_2(l)\Bigg|-l+\frac{1}{2}, -l, -2l, \frac{1}{2}, \frac{1}{2}\Bigg|\eta y\Bigg)
\end{equation}
appearing in the source function \eqref{sumrot}, which takes the following form
\begin{equation}
    u''(y)+\left(\dfrac{-2l}{y}+\dfrac{\eta}{2\left(\eta y-1\right)}+\dfrac{1}{2\left(y-1\right)}+\dfrac{1}{2\left(y-\frac{\mu-1}{\mu-\eta}\right)}\right)u'(y)+\dfrac{l\left(l-\frac{1}{2}\right)\eta y^2-\Theta^{(1)}_1(l)y-\Theta^{(1)}_2(l)/\eta}{y\left(\eta y-1\right)\left(y-1\right)\left(y-\frac{\mu-1}{\mu-\eta}\right)}u(y)=0.
\end{equation}
We will seek a perturbative solution $u(y)=u^{(0)}(y)+\eta u^{(1)}(y)$ of this equation (recall that, under the assumption $\frac{\lambda^2}{1-\left(\frac{a}{M}\right)^2}\ll 1$, we have $\mu=-\frac{r_+}{r_-}\frac{1}{\eta}+\mathcal{O}(\eta^0)$). The equation can then be rewritten as a homogeneous equation for the zeroth-order solution and an inhomogeneous equation for the first-order correction
\begin{equation}
    \begin{cases}
        \mathcal{L}^{(0)}u^{(0)}=0,
        \\[5pt]
        \mathcal{L}^{(0)}u^{(1)}=-\mathcal{L}^{(1)}u^{(0)}
    \end{cases},
    \label{regularizationsystem}
\end{equation}
where we have introduced the following operators
\begin{equation}
    \begin{aligned}
        \mathcal{L}^{(0)}=
        &-y(1-y)^2\partial^2_y+(1-y)\left(2l(1-y)+y\right)\partial_y+l^2(1-y)-\gamma^2_rm^2y
        \\[5pt]
        \mathcal{L}^{(1)}=
        &-y(1-y)\left(\dfrac{r_-}{r_+}-y(1-y)\right)\partial^2_y+\dfrac{1}{2}\left[\left(y+4l(1-y)\right)\left(\dfrac{r_-}{r_+}-y(1-y)\right)-y(1-y)(2y-1)\right]\partial_y+
        \\[5pt]
        &+\dfrac{1}{2}\left[l(2l+1)\left(\dfrac{r_-}{r_+}-y(1-y)\right)+l(1-y)(2y-1)-2\dfrac{r_-}{r_+}\gamma^2_rm^2y\right].
    \end{aligned}
\end{equation}
We seek a solution that is regular near $y=0$ and must satisfy the following initial conditions
\begin{equation}
    u(0)=1,\quad u'(0)=-\dfrac{l}{2}+\eta\dfrac{r_+-r_-}{4r_+}.
    \label{initialcondregularized}
\end{equation}
The first equation of the system \eqref{regularizationsystem} reduces to a hypergeometric equation, and its solution can therefore be written in either of the two equivalent forms
\begin{equation}
    \begin{aligned}
        u^{(0)}_{\pm}(y)=\left(1-y\right)^{\pm i\gamma_r m}\left[A_1\,{}_2F_1\left(-l,-l\pm 2i\gamma_r m,-2l\big|y\right)+A_2y^{2l+1}{}_2F_1\left(l+1,l+1\pm 2i\gamma_r m,2l+2\big|y\right)\right].
    \end{aligned}
\end{equation}
Note that here, as throughout the preceding text, we use the prescription that $l$ is not a positive integer. However, in what follows, it will be more convenient to consider $l$ to be a positive integer. In this case, the function takes the following form:
\begin{equation}
    \begin{aligned}
        {}_2F_1\left(-l,-l\pm 2i\gamma_r m,-2l\big|y\right)
        &=\underbrace{\sum_{k=0}^l\dfrac{l!(2l-k)!\left(-l\pm 2i\gamma_r m\right)_k}{(l-k)!(2l)!k!}y^k}_{f^{(\pm)}(y)}+
        \\[5pt]
        &+\dfrac{(-1)^l(l!)^2}{2(2l)!(2l+1)!}\dfrac{\Gamma(l+1\pm 2i\gamma_rm)}{\Gamma(-l\pm 2i\gamma_rm)}y^{2l+1}{}_2F_1\left(l+1,l+1\pm 2i\gamma_r m,2l+2\big|y\right).
    \end{aligned}
    \label{hypergeomfunctionpositiveinteger}
\end{equation}
No logarithmic contributions arise. One can verify that the initial conditions \eqref{initialcondregularized} at zeroth order imply $A_1=1$ but impose no constraints on the parameter $A_2$. Thus, we can choose it arbitrarily, for example, $A_2=-\frac{(-1)^l(l!)^2}{2(2l)!(2l+1)!}\frac{\Gamma(l+1\pm 2i\gamma_rm)}{\Gamma(-l\pm 2i\gamma_rm)}$, and the solution takes a simple form
\begin{equation}
    u^{(0)}_{\pm}(y)=(1-y)^{\pm i\gamma_rm}f^{(\pm)}(y).
\end{equation}
Note also that the freedom in choosing the parameter $A_2$ implies that the two branches of the solution corresponding to the $+$ and $-$ signs, if they differ at all, differ only starting at order $2l+1$ in $y$. Indeed, by differentiating the first equation of the system \eqref{regularizationsystem} and evaluating it at $y=0$, we find that the coefficient of $u^{(n+2)}(0)$ vanishes, while the coefficient of $u^{(n+1)}(0)$ is $-n+2l$. Thus, the coefficient of $y^{2l+1}$ in the expansion of $u^{(0)}(y)$ remains undetermined and can be chosen arbitrarily, as we did above. Since all the functions entering the original equation \eqref{regularizationsystem} are symmetric under $\gamma_rm\to -\gamma_rm$, the expansion coefficients below order $y^{2l+1}$ are independent of the choice of sign. For convenience, we fix the $+$ sign.

The solution of the inhomogeneous equation \eqref{regularizationsystem} determining the first-order correction can be written in the following form
\begin{equation}
    u^{(1)}(y)=B_1(y)u_1(y)+B_2(y)u_2(y),
\end{equation}
where we have introduced 
\begin{equation}
    \begin{aligned}
        &u_1(y)=(1-y)^{i\gamma_rm}{}_2F_1\left(-l,-l+2i\gamma_r m,-2l\big|y\right),\hspace{1.5mm} u_2(y)=(1-y)^{i\gamma_rm}y^{2l+1}{}_2F_1\left(l+1,l+1+ 2i\gamma_r m,2l+2\big|y\right),
        \\[5pt]
        &B_1(y)=-\int^y_{y_1}\dfrac{u_2(\xi)}{(2l+1)\xi^{2l+1}(1-\xi)}\mathcal{L}^{(1)}u^{(0)}(\xi)\text{d}\xi,\quad B_2(y)=\int^y_{y_2}\dfrac{u_1(\xi)}{(2l+1)\xi^{2l+1}(1-\xi)}\mathcal{L}^{(1)}u^{(0)}(\xi)\text{d}\xi,
    \end{aligned}
\end{equation}
and ${}_2F_1\left(-l,-l+2i\gamma_r m,-2l\big|y\right)$ is understood in the sense of \eqref{hypergeomfunctionpositiveinteger}. 

To determine the coefficient responsible for the divergence in the function $Z^{(\text{source})}(r)$, since we have already taken $l$ to be a positive integer, we need to find the coefficient of the logarithmic contribution. This contribution arises only at first order in $\eta$ and is due to the fact that $B'_2(y)$ contains a $\frac{1}{y}$ term in its Laurent expansion near $y=0$. Thus, we need to calculate the following residue:
\begin{equation}
    \underset{y=0}{\text{Res}}\left[\dfrac{1}{y^{2l+1}}\dfrac{\left(1-y\right)^{i\gamma_rm}f^{(+)}(y)}{(2l+1)(1-y)}\mathcal{L}^{(1)}u^{(0)}(y)\right].
\end{equation}
Here, we have replaced $u_1(y)$ with $\left(1-y\right)^{i\gamma_rm}f^{(+)}(y)$, since terms of order $y^{2l+1}$ and higher do not contribute to the residue. As $u^{(0)}$ is a solution of the zeroth-order equation, the expression $u^{(0)}\mathcal{L}^{(1)}u^{(0)}$ can be rewritten in the form, using the zeroth-order equation \eqref{regularizationsystem}, involving only first derivatives with respect to $y$. Since a total derivative does not affect the value of the residue, the expression of interest can be rewritten as follows
\begin{equation}
    \underset{y=0}{\text{Res}}\left[\dfrac{1}{(2l+1)y^{2l}}(1-y)^{2i\gamma_rm}\left(f^{(+)}(y)\right)^2\dfrac{\frac{r_-}{r_+}+(1-y)^2+4\gamma_r^2m^2y\left(\frac{r_-}{r_+}-(1-y)\right)}{4(1-y)^2}\right].
\end{equation}
Let us use the fact that $(1-y)^{i\gamma_rm}f^{(+)}(y)$ and $(1-y)^{-i\gamma_rm}f^{(-)}(y)$ can differ only starting at order $2l+1$. Therefore, we can replace one with the other without affecting the residue, obtaining the following expression
\begin{equation}
    \underset{y=0}{\text{Res}}\left[\dfrac{1}{(2l+1)y^{2l}}f^{(+)}(y)f^{(-)}(y)\dfrac{\frac{r_-}{r_+}+(1-y)^2+4\gamma_r^2m^2y\left(\frac{r_-}{r_+}-(1-y)\right)}{4(1-y)^2}\right].
\end{equation}
To calculate the residue, we need to find the coefficient of order $2l-1$ in the expansion of 
\begin{equation}
    f^{(+)}(y)f^{(-)}(y)\dfrac{\frac{r_-}{r_+}+(1-y)^2+4\gamma_r^2m^2y\left(\frac{r_-}{r_+}-(1-y)\right)}{4(1-y)^2},
\end{equation}
which, after some algebra, takes the following form
\begin{equation}
    \begin{aligned}
        \underset{y=0}{\text{Res}} =\dfrac{1}{2l+1}\Bigg[
        &a_{2l-1}\left(d_0-d^{(0)}\right)+a_{2l}\left(d^{(1)}-d^{(0)}\right)+\left(d^{(0)}+(2l-1)d^{(1)}\right)f^{(+)}(1)f^{(-)}(1)-
        \\[5pt]
        &-d^{(1)}\left(f^{(+)}{}'(1)f^{(-)}(1)+f^{(+)}(1)f^{(-)}{}'(1)\right)\Bigg],
    \end{aligned}
    \label{residue}
\end{equation}
where we have introduced $a_n$, the expansion coefficients of the product $f^{(+)}f^{(-)}$. Since both functions are polynomials of degree $l$, the coefficients $a_{2l}$ and $a_{2l-1}$ can be calculated explicitly, while
\begin{equation}
    d_0=\dfrac{r_++r_-}{4r_+},\quad d^{(0)}=\dfrac{r_-}{4r_+}-\gamma^2_rm^2,\quad d^{(1)}=\dfrac{r_-}{4r_+}\left(1+4\gamma^2_rm^2\right)
\end{equation}
are the coefficients arising in the expansion of 
\begin{equation}
    \dfrac{\frac{r_-}{r_+}+(1-y)^2+4\gamma_r^2m^2y\left(\frac{r_-}{r_+}-(1-y)\right)}{4(1-y)^2}=d_0+\sum_{n=1}^{\infty}\left(d^{(0)}+nd^{(1)}\right)y^n
\end{equation}
in powers of $y$. We then obtain the following relations:
\begin{equation}
    \begin{aligned}
        &f^{(+)}(1)f^{(-)}(1)=\left(\dfrac{l!}{(2l)!}\right)^2\prod_{k=1}^l\left(k^2+4\gamma^2_rm^2\right)
        \\[5pt]
        &f^{(+)}{}'(1)f^{(-)}(1)+f^{(+)}(1)f^{(-)}{}'(1)=-2l\dfrac{l-4\gamma^2_rm^2}{1+4\gamma^2_rm^2}\left(\dfrac{l!}{(2l)!}\right)^2\prod_{k=1}^l\left(k^2+4\gamma^2_rm^2\right)
        \\[5pt]
        &a_{2l}=\left(\dfrac{l!}{(2l)!}\right)^2\prod_{k=1}^l\left(k^2+4\gamma^2_rm^2\right),\quad a_{2l-1}=-\dfrac{2l(l+1)}{1+4\gamma^2_rm^2}\left(\dfrac{l!}{(2l)!}\right)^2\prod_{k=1}^l\left(k^2+4\gamma^2_rm^2\right).
    \end{aligned}
\end{equation}
Substituting all these expressions into \eqref{residue}, we find that the residue, and hence the coefficient of the logarithm, is given by
\begin{equation}
    \underset{y=0}{\text{Res}}=-\dfrac{r_+-r_-}{r_+}\dfrac{(l!)^2l(l+1)}{2(2l)!(2l+1)!}\prod_{k=1}^l\left(k^2+4\gamma^2_rm^2\right).
\end{equation}
This determines the coefficient $\frac{\Gamma(-2l)\hat{\Delta}_{2l+1}}{(2l+1)!}$ in the series in \eqref{sumrot} when working under the prescription that $l$ is not a positive integer. Thus, the coefficient $\hat{\Delta}_{2l+1}$ that we are looking for, which is responsible for the divergence, takes the following form
\begin{equation}
    \hat{\Delta}_{2l+1}=-\eta\dfrac{r_+-r_-}{r_+}\dfrac{(l!)^2l(l+1)}{2}\prod_{k=1}^l\left(k^2+4\gamma^2_rm^2\right).
\end{equation}
Therefore, we obtain the following divergent part of the function $Z^{\text{(source)}}(r)$:
\begin{equation}
    -\dfrac{\Gamma(-2l)\hat{\Delta}_{2l+1}}{\Gamma(2l+2)}\left(\dfrac{2M}{r}\right)^{2l+1}\left(\dfrac{r_+-r_-}{2M}\right)^{2l+1}\left(1-\dfrac{r_+}{r}\right)^{-l-1}\sum_{k=0}^{\infty}\dfrac{\hat{\Delta}_{2l+1+k}/\hat{\Delta}_{2l+1}\Gamma(2l+2)}{k!\Gamma(2l+2+k)}\left(\dfrac{r_+-r_-}{r_+-r}\right)^k.
\end{equation}

It remains to show that the ratio $\frac{\hat{\Delta}_{2l+1+k}}{\hat{\Delta}_{2l+1}}$ determines the coefficients of the function $Z^{(\mathrm{response})}$, which follows from the transformation of one function into the other under $l\to-l-1$. Indeed, the function $Z^{\text{(response)}}(r)$ is given by the following series 
\begin{equation}
    \begin{aligned}
        Z^{\text{response}}(r)=
        &\left(1-\dfrac{r_+}{r}\right)^{-l-1}\sum_{k=0}^{\infty}\dfrac{\Gamma(2l+2)\Delta'_k}{\eta^k\left(\eta\frac{\mu-1}{\mu-\eta}\right)^k\Gamma(2l+2+k)k!}\left(\eta\dfrac{r_+-r_-}{r_+-r}\right)^k =
        \\[5pt]
        =&\left(1-\dfrac{r_+}{r}\right)^{-l-1}\sum_{k=0}^{\infty}\dfrac{\Gamma(2l+2)\hat{\Delta}'_k}{\Gamma(2l+2+k)k!}\left(\dfrac{r_+-r_-}{r_+-r}\right)^k.
    \end{aligned}
\end{equation}
The recurrence relation for the coefficients $\hat{\Delta}'_k=\Delta'_k/\left(\eta\frac{\mu-1}{\mu-\eta}\right)^k$ takes the following form:
\begin{equation}
    \begin{aligned}
        &\hat{\Delta}'_k-\left(\hat{Q}'_{k-1}+\hat{R}'_{k-2}\right)\hat{\Delta}'_{k-1}+\hat{R}'_{k-2}\Bigg(\hat{P}'_{k-1}\left(\eta-1+\dfrac{\mu-\eta}{\mu-1}\right)+\hat{Q}'_{k-2}+\gamma_r^2m^2+
        \\
        &+\left((k-2)(k+2l)+l+1\right)\dfrac{(1-\eta)^2}{1-\mu}\Bigg)\hat{\Delta}'_{k-2}-\eta\dfrac{\mu-\eta}{\mu-1}\hat{P}'_{k-2}\hat{R}'_{k-2}\hat{R}'_{k-3}\hat{\Delta}'_{k-3}=0
        \\
        &\hat{\Delta}'_0=1,\quad\hat{\Delta}'_{-1}=0,\quad\hat{\Delta}'_{-2}=0,
    \end{aligned}
\end{equation}
where we have introduced
\begin{equation}
    \begin{aligned}
        &\hat{Q}'_k=(l+1)^2+\dfrac{1}{2}(l+1)\left(\eta-1+\dfrac{\mu-\eta}{\mu-1}\right)+k\left((k+1+2l)\left(\eta+\dfrac{\mu-\eta}{\mu-1}\right)+1+\dfrac{1}{2}\left(\eta-1+\dfrac{\mu-\eta}{\mu-1}\right)\right)
        \\
        &\hat{R}'_k=(k+1)(k+2l+2),\quad \hat{P}'_k=(k+l)\left(k+l+\dfrac{1}{2}\right).
    \end{aligned}
\end{equation}
The coefficients satisfy
\begin{equation}
    \hat{Q}_{2l+1+k}=\hat{Q}'_k,\quad\hat{R}_{2l+1+k}=\hat{R}'_k,\quad\hat{P}_{2l+1+k}=\hat{P}'_{k}.
    \label{coefrecurrencesymmetryRot}
\end{equation}
Let us consider the equations \eqref{recurrenceRot} for the coefficients at $k=2l+2$ and $k=2l+3$. Since $\hat{R}_{2l}=0$, we obtain the following two equations:
\begin{equation}
    \begin{aligned}
        &\hat{\Delta}_{2l+2}-\hat{Q}_{2l+1}\hat{\Delta}_{2l+1}=0
        \\[5pt]
        &\hat{\Delta}_{2l+3}-\left(\hat{Q}_{2l+2}+\hat{R}_{2l+1}\right)\hat{\Delta}_{2l+2}+\hat{R}_{2l+1}\Bigg(\hat{P}_{2l+2}\left(\eta-1+\dfrac{\mu-\eta}{\mu-1}\right)+\hat{Q}_{2l+1}+\gamma_r^2m^2+
        \\
        &+\left(l+1\right)\dfrac{(1-\eta)^2}{1-\mu}\Bigg)\hat{\Delta}_{2l+1}=0.
    \end{aligned}
\end{equation}
Now let us write the equations for the coefficients $\hat{\Delta}'_k$ at $k=1$ and $k=2$:
\begin{equation}
    \begin{aligned}
        &\hat{\Delta}'_1-\hat{Q}'_{0}=0
        \\[5pt]
        &\hat{\Delta}'_{2}-\left(\hat{Q}'_{1}+\hat{R}'_{0}\right)\hat{\Delta}'_{1}+\hat{R}'_{0}\Bigg(\hat{P}'_{1}\left(\eta-1+\dfrac{\mu-\eta}{\mu-1}\right)+\hat{Q}'_{0}+\gamma_r^2m^2+\left(l+1\right)\dfrac{(1-\eta)^2}{1-\mu}\Bigg)=0.
    \end{aligned}
\end{equation}
Using the relation between the coefficients \eqref{coefrecurrencesymmetryRot}, we find that, for any $k\geq0$, the following relation holds:
\begin{equation}
    \hat{\Delta}'_k=\dfrac{\hat{\Delta}_{2l+1+k}}{\hat{\Delta}_{2l+1}}.
\end{equation}
Thus, we have shown that the singular part (when $l\to l-\delta$ with $l$ a positive integer) of the function $Z^{(\mathrm{source})}$ takes the following form:
\begin{equation}
    \begin{aligned}
        Z^{\text{(source)}}(r)\supset\dfrac{1}{\delta}\eta\dfrac{r_+-r_-}{r_+}\dfrac{(l!)^2l(l+1)}{4(2l)!(2l+1)!}\prod_{k=1}^l\left(k^2+4\gamma_r^2m^2\right)\left(\dfrac{2M}{r}\right)^{2l+1}\left(\dfrac{r_+-r_-}{2M}\right)^{2l+1}Z^{\text{(response)}}(r).
    \end{aligned}
\end{equation}

\end{document}